\pdfoutput=1 %

\documentclass[11pt,letterpaper]{scrartcl}

\makeatletter
\DeclareOldFontCommand{\rm}{\normalfont\rmfamily}{\mathrm}
\DeclareOldFontCommand{\sf}{\normalfont\sffamily}{\mathsf}
\DeclareOldFontCommand{\tt}{\normalfont\ttfamily}{\mathtt}
\DeclareOldFontCommand{\bf}{\normalfont\bfseries}{\mathbf}
\DeclareOldFontCommand{\it}{\normalfont\itshape}{\mathit}
\DeclareOldFontCommand{\sl}{\normalfont\slshape}{\@nomath\sl}
\DeclareOldFontCommand{\sc}{\normalfont\scshape}{\@nomath\sc}
\makeatother

\usepackage[top=2.4cm, bottom=2.4cm, left=3.2cm, right=3cm,footskip=0.8cm]{geometry}

\usepackage[T1]{fontenc}
\usepackage[utf8]{inputenc}
\usepackage{abstract}

\usepackage[hidelinks]{hyperref}
\usepackage[parfill]{parskip}
\usepackage{slashed}
\usepackage{microtype}
\usepackage{csquotes}
\usepackage{graphicx}
\usepackage{amsmath}
\usepackage{mathtools}
\usepackage{amssymb}
\usepackage{braket}
\usepackage{array}
\usepackage{caption}
\usepackage{subcaption}
\usepackage{verbatim}
\usepackage{xcolor}

\usepackage[numbers,sort&compress]{natbib}

\usepackage[automark]{scrlayer-scrpage}
\clearpairofpagestyles
\ohead{\leftmark\ifstr{\rightmark}{\leftmark}{}{ -- \rightmark}}
\ofoot*{\centering\pagemark}
\usepackage{cleveref}

\usepackage[auth-sc,affil-it]{authblk}

\usepackage{scalefnt}
\newcommand{\abbrev}{\scalefont{.9}}
\newcommand{\IR}{\text{\abbrev IR}}

\newcommand{\UV}{\text{\abbrev UV}}
\newcommand{\QCD}{\text{\abbrev QCD}}

\newcommand{\PDF}{\text{\abbrev PDF}}

\newcommand{\LaMET}{\text{\abbrev LaMET}}

\newcommand{\DGLAP}{\text{\abbrev DGLAP}}
\newcommand{\ERBL}{\text{\abbrev ERBL}}

\newcommand{\GPD}{\text{\abbrev GPD}}
\newcommand{\GITD}{\text{\abbrev GITD}}
\newcommand{\MSBAR}{\text{\abbrev $\overline{\text{MS}}$}}
\newcommand{\LmuP}{\ensuremath{L_\mu^\mathcal{P}}}
\newcommand{\LmuQ}{\ensuremath{L_\mu^\mathcal{Q}}}

\newcommand{\abs}[1]{\lvert#1\rvert}

\newcommand{\zt}{\tilde{z}}
\newcommand{\alphas}{\ensuremath{\alpha_\text{s}}}

\newcounter{notecount}

\makeatletter
\renewcommand\maketitle{
	\begin{center}
		{\Large\bfseries\@title\par\vspace{0.3em}}
		{\scshape\@author, \@date}
	\end{center}
}
\makeatother

\newpairofpagestyles{firstpage}{
	\ohead*{\normalfont }%
	\ofoot*{\centering\pagemark}
}

\begin{document}
	\thispagestyle{firstpage}
	\title{Unpolarized gluon \GPD{}s from quasi- and pseudo-distributions at one loop: matching at nonzero skewness in all singlet channels}

	\author[1]{Christopher Monahan}
	\author[2]{Tobias Neumann}

	\affil[1]{Department of Physics, Colorado College, Colorado Springs, Colorado, USA}
	\affil[2]{Department of Physics, Southern Methodist University, Texas, USA}

	\date{}
	\maketitle

	\vspace{0.5cm}

	\begin{onecolabstract}
		Generalized parton distributions (\GPD{}s) encode the three-dimensional partonic structure of hadrons. In the absence of direct experimental measurements of gluon \GPD{}s, lattice \QCD{} provides a first-principles method for mapping this internal structure.
		Extracting \GPD{}s from lattice \QCD{} requires perturbative matching not only in the \MSBAR{} scheme, but also in the ratio and hybrid renormalization schemes used on the lattice, which have not yet been derived for off-forward gluon operators.
		We compute one-loop matching kernels at leading power in collinear kinematics for $O^{(3)}$ (built from the field-strength components with no index along the Wilson-line direction, $G^{0i}W G^{i0}+G^{ji}W G^{ij}$ with transverse $i,j$) and the unpolarized quark operator across all flavor-singlet channels, together with the five auxiliary collinear gluon-in-gluon structures in the \MSBAR{} scheme.
		We provide single-integral coordinate-space kernels for the pseudo-generalized Ioffe-time distributions (pseudo-\GITD{}s) and momentum-space pseudo- and quasi-\GPD{} kernels covering the $0<\xi<1$ and $\xi>1$ skewness regimes needed in hadronic convolutions.
		Our \MSBAR{} kernels reproduce our forward $O^{(3)}$ results as $\xi\to 0$ and agree with published off-forward calculations where they overlap, while explicitly retaining the $x=\pm\infty$ boundary distributions.

		In the \MSBAR{} scheme, nonzero skewness modifies the momentum-space kernels across the \DGLAP{}, \ERBL{}, and quasi-\GPD{} exterior regions without introducing discontinuities or $\delta$-function terms at $x=\pm\xi$, while leaving the forward endpoint contact terms of $O^{(3)}$ at $x=\pm 1$, the quasi-\GPD{} $1/\abs{x}$ tail coefficients, and the $x=\pm\infty$ boundary distributions unchanged from $\xi=0$.
		In the ratio and hybrid schemes for the gluon operator, however, the forward cancellations break down: normalizing by the forward zero-momentum matrix element leaves an uncanceled singlet-mixing remainder whenever the target's quark-to-gluon energy-momentum (spin-2) moment ratio at $(\xi,t)$ differs from its forward value, producing a short-distance logarithm at vanishing Ioffe time in the ratio scheme and a residual $1/\abs{x}$ tail and $x=\pm\infty$ boundary weight in the hybrid scheme.
		We derive explicit hadronic ratio and hybrid matching rules accounting for this remainder, and supply all kernels and scheme rules in a machine-readable Mathematica ancillary file.
	\end{onecolabstract}

	\newpage
	\tableofcontents

	\pagestyle{scrheadings}

	\newpage
\section{Introduction}
\label{sec:intro}

Generalized parton distributions (\GPD{}s)~\cite{Muller:1994ses,Ji:1996nm,Radyushkin:1996nd,Radyushkin:1996ru,Radyushkin:1997ki,Ji:1998pc,Goeke:2001tz,Diehl:2003ny,Belitsky:2005qn,Guo:2026swz} encode the spatial and momentum structure of hadrons and, through Ji's sum rule~\cite{Ji:1996ek,Diehl:2003ny}, provide experimental access to the total angular momentum of quarks and gluons in the proton. There are currently no direct experimental measurements of $x$-dependent gluon \GPD{}s (beyond indirect constraints~\cite{Guo:2024wxy}), but they will be probed at the Electron-Ion Collider through exclusive vector-meson production~\cite{AbdulKhalek:2021gbh}.
On a Euclidean lattice, where light-cone correlators cannot be evaluated directly, equal-time correlators of spatially separated fields are matched perturbatively onto light-cone distributions~\cite{Cichy:2018mum,Constantinou:2020hdm} via large-momentum effective theory (\LaMET{})~\cite{Ji:2013dva,Xiong:2013bka,Ji:2014gla,Ji:2020ect} for quasi-distributions or short-distance factorization~\cite{Radyushkin:2017cyf,Orginos:2017kos,Radyushkin:2017lvu,Ma:2017pxb,Radyushkin:2018cvn,Zhang:2018ggy,Izubuchi:2018srq} for pseudo-distributions.
Local-operator lattice studies have determined the proton's gluon gravitational form factors~\cite{Shanahan:2018pib,Pefkou:2021fni,Hackett:2023rif}, whereas lattice studies of $x$-dependent \GPD{}s have so far been limited to quarks~\cite{Chen:2019lcm,Alexandrou:2020zbe,Lin:2020rxa,Ding:2024saz,Cichy:2026xrh}, with gluon \GPD{}s yet to be computed.
This work provides the one-loop perturbative matching input needed to carry out those calculations.

In forward kinematics, with the spatial Wilson line along the $z$-direction, one-loop gluon quasi-\PDF{} matching and renormalization analyses~\cite{Wang:2017qyg,Zhang:2018diq,Wang:2019tgg} and exploratory lattice work~\cite{Fan:2018dxu} preceded lattice studies of the unpolarized gluon \PDF{}~\cite{Fan:2020cpa,HadStruc:2021wmh,Fan:2021bcr,Salas-Chavira:2021wui,Fan:2022kcb,Delmar:2023agv,Good:2023ecp,Delmar:2026ltr,Good:2026mlh}.
These studies have converged on the equal-time field-strength combination $O^{(3)}=\mathcal{G}^{0ii0}+\mathcal{G}^{jiij}$ ($i,j\in\{1,2\}$ transverse, where $\mathcal{G}^{\mu\nu\rho\sigma}$ denotes the gauge-linked $G^{\mu\nu}W G^{\rho\sigma}$ correlator), introduced by Balitsky, Morris and Radyushkin~\cite{Balitsky:2019krf,Balitsky:2021qsr} and denoted $O^{(3)}$ by Good, Hasan and Lin~\cite{Good:2024iur}.
Initial \LaMET{} determinations of the nucleon gluon \PDF{} focused on $O^{(3)}$ alone~\cite{Good:2025daz,NieMiera:2025mwj,ChenChen:2025amm}, while at the time of ref.~\cite{Good:2024iur} only the ratio-scheme pseudo-\PDF{} matching kernels had been explicitly derived for $O^{(3)}$~\cite{Balitsky:2019krf}.
We subsequently computed the complete one-loop forward matching for $O^{(3)}$ across all flavor-singlet channels in coordinate, pseudo-\PDF{} and quasi-\PDF{} forms~\cite{Monahan:2026skv}.
An independent open-index forward analysis~\cite{Deng:2026pch}, in which $O^{(3)}$ corresponds to the projection $g^{ij}(\widetilde{O}_{g,tijt}+\widetilde{O}_{g,\perp ij\perp})$, reports agreement with these $O^{(3)}$ kernels and extends forward ratio- and hybrid-scheme matching, with renormalization-group resummation, to additional gluon operator projections.
Those forward results clarified three features that enter practical lattice extractions: the quasi-\PDF{} kernel has operator-dependent endpoint contact terms at $x=\pm 1$, specific $1/\abs{x}$ tails at large $\abs{x}$, and boundary distributions at $x=\pm\infty$.
In the ratio scheme, dividing by the zero-momentum correlator normalizes the reduced pseudo-distribution to unity at vanishing Ioffe time ($\nu=0$) and removes the short-distance scale logarithm. For the gluon operator, the corresponding matching relation takes the quark-to-gluon momentum-fraction ratio as input.

Away from the forward limit, one-loop matching at nonzero skewness $\xi\neq 0$ has been derived for quark operators in coordinate space~\cite{Radyushkin:2019owq} (applied in the $(\nu,\bar\nu)$ formulation in ref.~\cite{Dutrieux:2026grg}) and for quark quasi-\GPD{}s in momentum space~\cite{Ji:2015qla,Xiong:2015nua,Liu:2019urm,Ma:2022ggj}.
In the gluon sector, Yao, Ji and Zhang computed the one-loop matching at vanishing squared momentum transfer $t=0$ across the singlet channels for the $z$-indexed operators $O_{g,u}$ and $O_{g,u}^{\text{full}}$ (defined in \cref{sec:operator})~\cite{Yao:2022vtp}, and Ma et al.\ studied factorization for gluon quasi-\GPD{}s built from longitudinally projected field strengths~\cite{Ma:2022gty} (with the coordinate- and momentum-space dimensional-regularization prescriptions in the gluon--quark mixing channel reconciled in ref.~\cite{Ji:2025cbb}).
Both calculations use operators carrying a field-strength index along the Wilson-line direction $z$, in contrast to $O^{(3)}$.
Meanwhile, Schoenleber et al.\ constructed a Lorentz-covariant parameterization of off-forward gluon matrix elements on the lattice and identified perturbative matching as the next step toward lattice gluon \GPD{}s~\cite{Schoenleber:2024auy}; Ji, Schoenleber, Sufian and Syritsyn completed the one-loop \MSBAR{} matching in ref.~\cite{Ji:2026cpj}, which appeared while we were finalizing this manuscript (see the Note added at the end of \cref{sec:conclusions}).

Extracting gluon \GPD{}s from lattice matrix elements of $O^{(3)}$ requires the off-forward matching kernels at $\xi\neq 0$ across all four flavor-singlet channels. This includes kernels in coordinate space and in the pseudo-\GPD{} and quasi-\GPD{} representations, together with their conversions to the ratio and hybrid renormalization schemes used on the lattice.
Nonzero skewness introduces internal region boundaries at $x=\pm\xi$ that approach $x=\pm 1$ as $\xi\to 1$, and both the ratio and hybrid schemes continue to normalize by a forward zero-momentum matrix element.
A direct off-forward calculation is therefore needed to determine whether the forward large-$\abs{x}$ tails, boundary distributions, endpoint contact terms and scheme normalizations persist at finite $\xi$, and whether Dirac $\delta$-function contributions appear at $x=\pm\xi$.

In this paper we compute the one-loop \MSBAR{}, ratio-scheme and hybrid-scheme matching kernels for $O^{(3)}$ and for the unpolarized quark operator at $\xi\neq 0$, together with the five auxiliary collinear gluon-in-gluon structures in the \MSBAR{} scheme.
We work with massless partonic states in collinear $t=0$ kinematics at leading power across the gluon-in-gluon, gluon-in-quark, quark-in-gluon and quark-in-quark channels. We derive single-integral coordinate-space kernels for pseudo-generalized Ioffe-time distributions (pseudo-\GITD{}s) and momentum-space pseudo- and quasi-\GPD{} kernels covering both $0<\xi<1$ and the $\xi>1$ regime required in hadronic convolutions.
As $\xi\to 0$, our \MSBAR{} kernels reproduce our forward results~\cite{Monahan:2026skv}, and our ratio- and hybrid-scheme kernels reproduce the corresponding forward limits (with the operator, prescription, and short-distance-shift relations to refs.~\cite{Ji:2020brr,Chou:2022drv,Chen:2024jkb,Good:2025daz,Deng:2026pch} detailed in \cref{app:literature}).
At $\xi\neq 0$, we reproduce the coordinate-space kernels and, away from $x=\pm 1$, the quasi-\GPD{} densities of Yao, Ji and Zhang~\cite{Yao:2022vtp}, the coordinate-space quark matching of refs.~\cite{Radyushkin:2019owq,Dutrieux:2026grg}, and---up to the omitted $x=\pm\infty$ boundary distributions---the unpolarized \MSBAR{} kernels of Ji, Schoenleber, Sufian and Syritsyn~\cite{Ji:2026cpj}.

Our main finding is that skewness modifies the \MSBAR{} momentum-space kernels pointwise without introducing $\delta$-function terms at $x=\pm\xi$ or altering the forward $1/\abs{x}$ tails, $x=\pm\infty$ boundary distributions, or $O^{(3)}$ contact terms at $x=\pm 1$; away from $x=\pm\infty$, this \MSBAR{} structure agrees with ref.~\cite{Ji:2026cpj}.
By contrast, in the gluon ratio and hybrid schemes, singlet mixing in the numerator leaves an uncanceled remainder when normalized by the forward zero-momentum denominator, governed by the target's spin-2 quark-to-gluon moment mismatch at $(\xi,t)$: a short-distance $\log\zt^2$ term at $\nu\to 0$ in the reduced gluon pseudo-\GITD{}, and a residual $1/\abs{x}$ tail and $x=\pm\infty$ boundary weight in the hybrid gluon quasi-\GPD{}.
We set up the calculation in \cref{sec:calculation}, then present the \MSBAR{} coordinate-space kernels in \cref{sec:results}. In \cref{sec:schemes} we derive the ratio and hybrid scheme conversions. We collect all momentum-space kernels, auxiliary gluon structures, literature comparisons and the Mathematica ancillary file in \cref{app:momentum,app:auxiliary,app:literature,app:ancillary}.\par
\section{Calculation}
\label{sec:calculation}

\subsection{Kinematics and conventions}
\label{sec:conventions}

We consider the equal-time quark and gluon correlators of ref.~\cite{Monahan:2026skv} between hadron states $H(p)$ and $H(p')$ of unequal momenta, with the fields placed symmetrically at $\pm z/2$,
\begin{align}
\label{eq:gpd-matelem}
\mathcal{Q}^{\text{bare}}_\Gamma = {} & \braket{H(p') \mid \overline{\Psi}(z/2) \tau_f \Gamma \,W(z/2,-z/2) \Psi(-z/2) \mid H(p)\,} \,, \quad \Gamma = \gamma^0 \,, \nonumber \\
\mathcal{G}^{\mu\nu\rho\sigma,\text{bare}} = {} & \braket{H(p') \mid G^{\mu\nu}(z/2) W(z/2,-z/2) G^{\rho\sigma}(-z/2) \mid H(p)\,} \,, \nonumber \\
O^{(3)} = {} & \mathcal{G}^{0ii0,\text{bare}} + \mathcal{G}^{jiij,\text{bare}} \,, \quad i,j\in\{1,2\} \,.
\end{align}%
Here $W(z/2,-z/2)$ is the straight spatial Wilson line along $z^\mu=(0,0,0,\zt)$ in the fundamental or adjoint representation, $\tau_f$ is the projector onto quark flavor $q$, and each repeated upper transverse index $i$ or $j$ in $O^{(3)}$ is summed independently over $\{1,2\}$ with unit Euclidean weight.
Under Wick rotation to Euclidean space, $\mathcal{G}^{0ii0}$ and $\mathcal{G}^{jiij}$ acquire a relative minus sign (cf.\ ref.~\cite{Good:2024iur}).
We use the mostly-minus metric with $z^2=-\zt^2$ ($\zt>0$) and define light-cone components $v^\pm=(v^0\pm v^3)/\sqrt{2}$. We parameterize the off-forward kinematics by the average momentum $P$, momentum transfer $\Delta$, and skewness $\xi$ in the convention of ref.~\cite{Ji:1998pc}, together with the Ioffe-time~\cite{Braun:1994jq} invariants $\nu$ and $\bar\nu$~\cite{Dutrieux:2026grg}:
\begin{align}
\label{eq:gpd-kin}
P = {} & \frac{p+p'}{2} \,, \quad \Delta = p'-p \,, \quad t = \Delta^2 \,, \nonumber \\
\xi = {} & -\frac{\Delta^+}{2P^+} \,, \quad \nu = -P\cdot z = \zt P^z \,, \quad \bar\nu = \xi\nu \,.
\end{align}%
In collinear massless kinematics, $\bar\nu=\xi\nu=\Delta\cdot z/2$; for a massive hadron at $t\neq 0$, the off-light-cone skewness $\eta=-\Delta\cdot z/(2P\cdot z)$ differs from $\xi$ by kinematic power corrections, with $\eta\nu=\Delta\cdot z/2$.
A lattice correlator evaluated at asymmetric endpoints $(z,0)$ converts to our symmetric placement $(z/2,-z/2)$ via the translation phase $e^{-i\Delta\cdot z/2}$ ($e^{-i\bar\nu}$ in collinear kinematics).
With the fields oriented from $-z/2$ to $+z/2$ and $p'=p$ ($\xi=0$, $t=0$), the kinematic variables and correlators reduce to those in ref.~\cite{Monahan:2026skv} using the replacement $p\to P$.

The space-like correlators match onto the light-cone \GPD{}s~\cite{Ji:1998pc,Diehl:2003ny} of a spin-$1/2$ hadron of mass $m$, written in the parameterization of ref.~\cite{Diehl:2003ny} adapted to our field orientation.
Their Fourier transforms over $x$ at fixed $\xi$ define the light-cone generalized Ioffe-time distributions (\GITD{}s) $\mathcal{H}_g$ and $\mathcal{H}_q$~\cite{Dutrieux:2026grg}:
\begin{align}
\label{eq:gpd-lc}
& \frac{1}{P^+}\int_{-\infty}^{\infty}\frac{\mathrm{d}z^-}{2\pi}\,e^{-ixP^+z^-}\braket{H(p') \mid G^{+\mu}(z^-/2)\,W(z^-/2,-z^-/2)\,G_{\mu}{}^{+}(-z^-/2) \mid H(p)\,} \nonumber \\
& \quad = \frac{1}{2P^+}\Big[ H_g(x,\xi,t;\mu^2)\,\bar{u}(p')\gamma^+u(p) + E_g(x,\xi,t;\mu^2)\,\bar{u}(p')\frac{i\sigma^{+\alpha}\Delta_\alpha}{2m}u(p) \Big] \,, \nonumber \\
& \frac{1}{2}\int_{-\infty}^{\infty}\frac{\mathrm{d}z^-}{2\pi}\,e^{-ixP^+z^-}\braket{H(p') \mid \overline{\Psi}(z^-/2)\,\tau_f\gamma^+\,W(z^-/2,-z^-/2)\,\Psi(-z^-/2) \mid H(p)\,} \nonumber \\
& \quad = \frac{1}{2P^+}\Big[ H_q(x,\xi,t;\mu^2)\,\bar{u}(p')\gamma^+u(p) + E_q(x,\xi,t;\mu^2)\,\bar{u}(p')\frac{i\sigma^{+\alpha}\Delta_\alpha}{2m}u(p) \Big] \,, \nonumber \\
& \mathcal{H}_i(\nu,\bar\nu,t;\mu^2) = \int_{-1}^{1}\mathrm{d}x\,e^{-ix\nu}\,H_i(x,\xi,t;\mu^2) \,, \quad i = g, q \,.
\end{align}%
Here $H_g$ is even in $x$ with forward limit $H_g(x,0,0)=x\,g(x)$ for $x>0$.
On the lattice side, the hadronic matrix elements in \cref{eq:gpd-matelem} are decomposed into invariant amplitudes by projecting out the spinor structures that separate the $H$ and $E$ contributions~\cite{Bhattacharya:2022aob,Bhattacharya:2024qpp,HadStruc:2024rix,Schoenleber:2024auy,Chu:2025kew,Dutrieux:2026grg}.
At tree level, the resulting pseudo-\GITD{} (\cref{sec:operator}) then coincides with the light-cone \GITD{} $\mathcal{H}_i$.

We compute the matching kernels between massless on-shell quark and gluon states in collinear $t=0$ kinematics, with incoming momentum $p=(1+\xi)P$ and outgoing momentum $p'=(1-\xi)P$ along the $z$ direction.
Mirroring the hadronic decomposition, we divide the partonic matrix elements by their external spinor or polarization structures: $\bar{u}(p')\gamma^+u(p)/(2P^+)$ for quarks, and $p^+p'^+/(P^+)^2\,(-\varepsilon'^*\cdot\varepsilon)$ per physical polarization for gluons. For collinear kinematics the external gluon polarization vectors coincide, $\varepsilon(p',\lambda)=\varepsilon(p,\lambda)$, and are summed with the axial gauge vector $n\propto z$ as in ref.~\cite{Monahan:2026skv}.
Under this normalization, the tree-level partonic \GITD{}s reduce to the $\xi$-independent phases $e^{-i\nu}$ for a quark and $e^{-i\nu}+e^{i\nu}$ for a gluon, ensuring the entire $\xi$ dependence of the matched one-loop amplitudes appears in the matching kernels.

Lattice matrix elements at $\xi\neq 0$ carry a nonzero squared momentum transfer $t$, yet the leading-power matching kernel can be extracted at collinear $t=0$ provided no non-analytic $1/t$ enhancement enters the difference between the equal-time operator ($O^{(3)}$ or $\overline{\Psi}\tau_f\gamma^0 W\Psi$) and its light-cone counterpart ($G^{+\mu}W G_\mu{}^{+}$ or $\overline{\Psi}\tau_f\gamma^+ W\Psi$).
We verified by an explicit one-loop off-collinear ($\Delta_\perp\neq 0$) calculation in the leading-twist ($z^2\to 0$) limit at fixed $\nu$ that $1/t$-enhanced diagrams arise in each operator separately, but cancel in the difference across the gluon-in-gluon, gluon-in-quark and quark-in-quark channels and all external helicities (while the quark-in-gluon channel has no $t$-channel gluon exchange).
The collinear $t=0$ evaluation therefore determines the complete leading-power matching kernel; power corrections proportional to $t z^2$ and $m^2 z^2$---both kinematic target-mass and momentum-transfer corrections and genuine higher-twist contributions---lie beyond the scope of this work.
Operator-level factorization implies that the same perturbative kernels govern the full hadronic matrix element containing both $H_{g,q}$ and $E_{g,q}$. This argument was first presented in ref.~\cite{Liu:2019urm} based on the operator product expansion for isovector quark quasi-\GPD{}s, and established for the longitudinally projected gluon operator via collinear diagram expansion in ref.~\cite{Ma:2022gty}. A one-loop calculation in massless parton states, however, does not test this relation for $E_{g,q}$.

\subsection{The correlator and the operator}
\label{sec:operator}

In collinear kinematics, both external momenta lie along $P^\mu$, so the Lorentz tensors decomposing the spinor-projected gluon correlator $\mathcal{G}^{\mu\nu\rho\sigma,\text{bare}}$ are those of the forward calculation~\cite{Monahan:2026skv} with $p^\mu\to P^\mu$ (we retain the hadronic argument $t$ in the form factors for the matching relations below, while the perturbative kernels are evaluated at $t=0$):
\begin{align}
\label{eq:gpd-decomp}
\mathcal{G}^{\mu\nu\rho\sigma,\text{bare}} = {} & \left( g^{\mu\rho} P^\nu P^\sigma - g^{\mu\sigma} P^\nu P^\rho - g^{\nu\rho} P^\mu P^\sigma + g^{\nu\sigma} P^\mu P^\rho \right) \mathcal{M}_{PP}^{g,\text{bare}}(\nu,\bar\nu,t,z^2) \nonumber \\
& \quad + \left( g^{\mu\rho} z^\nu z^\sigma - g^{\mu\sigma} z^\nu z^\rho - g^{\nu\rho} z^\mu z^\sigma + g^{\nu\sigma} z^\mu z^\rho \right) \mathcal{M}_{zz}^{g,\text{bare}}(\nu,\bar\nu,t,z^2) \nonumber \\
& \quad + \left( g^{\mu\rho} z^\nu P^\sigma - g^{\mu\sigma} z^\nu P^\rho - g^{\nu\rho} z^\mu P^\sigma + g^{\nu\sigma} z^\mu P^\rho \right) \mathcal{M}_{zP}^{g,\text{bare}}(\nu,\bar\nu,t,z^2) \nonumber \\
& \quad + \left( g^{\mu\rho} P^\nu z^\sigma - g^{\mu\sigma} P^\nu z^\rho - g^{\nu\rho} P^\mu z^\sigma + g^{\nu\sigma} P^\mu z^\rho \right) \mathcal{M}_{Pz}^{g,\text{bare}}(\nu,\bar\nu,t,z^2) \nonumber \\
& \quad + \left( P^\mu z^\nu - P^\nu z^\mu \right) \left( P^\rho z^\sigma - P^\sigma z^\rho \right) \mathcal{M}_{PPzz}^{g,\text{bare}}(\nu,\bar\nu,t,z^2) \nonumber \\
& \quad + \left( g^{\mu\rho} g^{\nu\sigma} - g^{\mu\sigma} g^{\nu\rho} \right) \mathcal{M}_{gg}^{g,\text{bare}}(\nu,\bar\nu,t,z^2) \,.
\end{align}%
Following ref.~\cite{Monahan:2026skv}, we define the tilde form factors
\begin{align}
\label{eq:gpd-tilde-ff}
\widetilde{\mathcal{M}}^g_{PP} &= (P^z)^2\mathcal{M}^g_{PP} \,, &
\widetilde{\mathcal{M}}^g_{zz} &= \zt^2\mathcal{M}^g_{zz} \,, &
\widetilde{\mathcal{M}}^g_{zP} &= \nu\mathcal{M}^g_{zP} \,, \nonumber \\
\widetilde{\mathcal{M}}^g_{Pz} &= \nu\mathcal{M}^g_{Pz} \,, &
\widetilde{\mathcal{M}}^g_{PPzz} &= \nu^2\mathcal{M}^g_{PPzz} \,, &
\widetilde{\mathcal{M}}^g_{gg} &= \mathcal{M}^g_{gg} \,.
\end{align}
For quarks in $d=4-2\epsilon$ dimensions, we extract the pseudo-\GITD{} $\mathcal{M}^q_{PP}$ from
\begin{equation}
\label{eq:gpd-quark-decomp}
\mathcal{Q}^{\text{bare}}_{\gamma^\alpha} = \eta_{PP}\,P^\alpha\mathcal{M}^{q,\text{bare}}_{PP} + z^\alpha\mathcal{M}^{q,\text{bare}}_z \,,
\end{equation}
with $\eta_{PP}=d/2$ ($\eta_{PP}=2$ in four dimensions).
At leading power, $O^{(3)}$ isolates $\widetilde{\mathcal{M}}^g_{PP}$ alone without contamination from the five auxiliary structures, all of which vanish at tree level.
Dropping the bare label after renormalization (\cref{sec:renormalization}), we define the renormalized gluon pseudo-\GITD{} $M_g$ so that its tree-level amplitude coincides with $\mathcal{H}_g$:
\begin{align}
\label{eq:gpd-Mg-def}
M_g(\nu,\bar\nu,t,z^2) = {} & {-}2\,\mathcal{M}^g_{PP}(\nu,\bar\nu,t,z^2) \,.
\end{align}%
At leading power in four dimensions, where $(P^0)^2=(P^z)^2$ up to power corrections,
\begin{equation}
\label{eq:gpd-O3-Mpp}
O^{(3)} = 2\widetilde{\mathcal{M}}^g_{PP} = 2(P^z)^2\mathcal{M}^g_{PP} \,,
\end{equation}
so $M_g=-O^{(3)}/(P^z)^2$ after spinor projection and renormalization.

Any spatial gluon operator $O$ that expands into the six tilde form factors with constant weight ratios $c_k/c_{PP}$ has a coordinate-space matching kernel given by the tree-normalized sum of component kernels $\mathcal{C}_{gg,k}(\alpha,\bar\nu)$ associated with $\widetilde{\mathcal{M}}^g_k$ (\cref{sec:forms,app:auxiliary}).
For comparison with ref.~\cite{Yao:2022vtp}, we also consider their $z$-weighted gluon bilinear $\mathbf{F}_{\mu\nu}(z_1,z_2)=z_{12}^\rho G_{\rho\mu}(z_1)W(z_1,z_2)G_{\nu\sigma}(z_2)z_{12}^\sigma$ ($z_{12}=z_1-z_2$) contracted either over transverse indices, $O_{g,u}=g^{\mu\nu}_\perp\mathbf{F}_{\mu\nu}$, or over all Lorentz indices, $O_{g,u}^{\text{full}}=g^{\mu\nu}\mathbf{F}_{\mu\nu}$.
In four dimensions, the decompositions for $O^{(3)}$, $O_{g,u}$, and $O_{g,u}^{\text{full}}$ read
\begin{align}
\label{eq:gpd-gg-weights}
\mathcal{C}_{gg,O}(\alpha,\bar\nu) = {} & \sum_k \frac{c_k}{c_{PP}}\,\mathcal{C}_{gg,k}(\alpha,\bar\nu) \quad \text{for} \quad O = \sum_k c_k\,\widetilde{\mathcal{M}}^g_{k} \,, \nonumber \\
\frac{O}{c_{PP}} = {} & \widetilde{\mathcal{M}}^g_{PP} \quad \text{for} \quad O = O^{(3)} \,, \nonumber \\
& \widetilde{\mathcal{M}}^g_{PP} + \widetilde{\mathcal{M}}^g_{zz} + \widetilde{\mathcal{M}}^g_{zP} + \widetilde{\mathcal{M}}^g_{Pz} - \widetilde{\mathcal{M}}^g_{gg} \quad \text{for} \quad O = O_{g,u} \,, \nonumber \\
& \widetilde{\mathcal{M}}^g_{PP} + \frac{3}{2}\,\big(\widetilde{\mathcal{M}}^g_{zz} + \widetilde{\mathcal{M}}^g_{zP} + \widetilde{\mathcal{M}}^g_{Pz} - \widetilde{\mathcal{M}}^g_{gg}\big) + \frac{1}{2}\,\widetilde{\mathcal{M}}^g_{PPzz} \quad \text{for} \quad O = O_{g,u}^{\text{full}} \,.
\end{align}%
Here the overall coefficient is $c_{PP}=2$ for $O^{(3)}$~\cite{Monahan:2026skv} and $c_{PP}=-2\zt^2$ for both $O_{g,u}$ and $O_{g,u}^{\text{full}}$ (with $-\zt^2$ canceling in $c_k/c_{PP}$).
Eliminating the common auxiliary combination $\widetilde{\mathcal{M}}^g_{zz}+\widetilde{\mathcal{M}}^g_{zP}+\widetilde{\mathcal{M}}^g_{Pz}-\widetilde{\mathcal{M}}^g_{gg}$ between $O_{g,u}$ and $O_{g,u}^{\text{full}}$ links the $O^{(3)}$ kernel to those of ref.~\cite{Yao:2022vtp} via $\mathcal{C}_{gg,PPzz}$:
\begin{align}
\label{eq:gpd-O3-identity}
\mathcal{C}_{gg,O^{(3)}}(\alpha,\bar\nu) = {} & 3\,\mathcal{C}_{gg,O_{g,u}}(\alpha,\bar\nu) - 2\,\mathcal{C}_{gg,O_{g,u}^{\text{full}}}(\alpha,\bar\nu) + \mathcal{C}_{gg,PPzz}(\alpha,\bar\nu) \,.
\end{align}

\subsection{One loop and renormalization}
\label{sec:renormalization}

We compute the one-loop off-forward matrix elements with the same diagrammatic setup, form-factor projections and integration-by-parts reduction as ref.~\cite{Monahan:2026skv}, keeping both external momenta $p$ and $p'$ at arbitrary skewness $\xi$ in $d=4-2\epsilon$ dimensions.
We evaluate the amplitudes in general covariant $R_\xi$ gauge with gauge parameter $\xi_G$ and verify explicitly that $\xi_G$ cancels across every assembled form factor in $d$ dimensions (dropping out diagram by diagram in the gluon-in-quark and quark-in-gluon channels), after which Feynman gauge ($\xi_G=1$) suffices.
In dimensional regularization with $\epsilon_\UV=\epsilon_\IR$ and $\operatorname{Tr}\mathbf{1}=d$, we adopt the counting conventions of ref.~\cite{Monahan:2026skv}: the transverse index sum of $O^{(3)}$ is continued to $d-2$ directions in the gluon-in-quark channel, external gluon polarizations are averaged over $2$ states in gluon-in-gluon and $d-2$ in quark-in-gluon, and the Dirac-trace factor $d/4$ is divided out in the quark-in-quark, gluon-in-quark and quark-in-gluon channels.

At fixed separation $\zt\neq 0$, operator renormalization is independent of the external states~\cite{Wang:2017eel,Zhang:2018diq,Li:2018tpe,Braun:2020ymy,Gavriel:2024qii}, so the forward \MSBAR{} counterterms of ref.~\cite{Monahan:2026skv}---including the $6\times 6$ gluon form-factor counterterm matrix---remove all ultraviolet (\UV{}) $1/\epsilon$ poles identically in $\xi$ across all channels and all six gluon form factors.
In each channel, the $1/\epsilon$ pole remaining in the leading-twist form factor after operator renormalization matches the collinear singularity of the light-cone \GPD{}, given for every $\xi$ by the one-loop Balitsky--Braun light-ray evolution kernel~\cite{Balitsky:1987bk} (see also refs.~\cite{Belitsky:2005qn,Braun:2019qtp}) convolved with the tree-level distribution.
Subtracting this collinear pole through the matching relation leaves a finite one-loop coordinate-space matching kernel.

\subsection{From coordinate to momentum space}
\label{sec:forms}

In coordinate space, the renormalized gluon and quark pseudo-\GITD{}s $M_g$ and $\mathcal{M}^q_{PP}$ match onto the light-cone \GITD{}s $\mathcal{H}_g$ and $\mathcal{H}_q$ through a single integral over $\alpha\in[0,1]$,
\begin{align}
\label{eq:gpd-match-coord}
M_g(\nu,\bar\nu,t,z^2) = {} & \mathcal{H}_g(\nu,\bar\nu,t;\mu^2) + \frac{\alphas}{2\pi}\int_0^1\mathrm{d}\alpha\,\Big\{ \mathcal{C}_{gg,PP}(\alpha,\bar\nu)\,\mathcal{H}_g(\alpha\nu,\alpha\bar\nu,t;\mu^2) \nonumber \\
& \quad + \mathcal{C}_{gq,PP}(\alpha,\bar\nu)\,\frac{i}{\nu}\sum_q\Big[\mathcal{H}_q(\alpha\nu,\alpha\bar\nu,t;\mu^2) - \mathcal{H}_q(-\alpha\nu,-\alpha\bar\nu,t;\mu^2)\Big] \Big\} \,, \nonumber \\
\mathcal{M}^q_{PP}(\nu,\bar\nu,t,z^2) = {} & \mathcal{H}_q(\nu,\bar\nu,t;\mu^2) + \frac{\alphas}{2\pi}\int_0^1\mathrm{d}\alpha\,\Big\{ \mathcal{C}_{qq,PP}(\alpha,\bar\nu)\,\mathcal{H}_q(\alpha\nu,\alpha\bar\nu,t;\mu^2) \nonumber \\
& \quad - i\nu\,\mathcal{C}_{qg,PP}(\alpha,\bar\nu)\,\mathcal{H}_g(\alpha\nu,\alpha\bar\nu,t;\mu^2) \Big\} \,,
\end{align}%
where $\sum_q$ runs over active quark flavors, and the kernels $\mathcal{C}_{ij,PP}(\alpha,\bar\nu)$ include their channel color factors and depend on $\mu$ through $\LmuP=\log(e^{2\gamma_\text{E}}\zt^2\mu^2/4)$~\cite{Monahan:2026skv}.
In the matching kernels $\mathcal{C}_{ij,PP}(\alpha,\bar\nu)$, skewness enters solely through $\bar\nu=\xi\nu$, matching the $(\nu,\bar\nu)$ formulation of ref.~\cite{Dutrieux:2026grg}; at $\xi=t=0$ (where $\bar\nu=0$ for all $\nu$), \cref{eq:gpd-match-coord} reduces directly to the forward matching of ref.~\cite{Monahan:2026skv}.

Fourier-transforming the pseudo-\GITD{}s over $\nu$ at fixed $\xi$ and $z^2$ defines the momentum-space pseudo-\GPD{}s,
\begin{align}
\label{eq:gpd-pseudo-def}
H_g^{\text{pseudo}}(x,\xi,t,z^2) = {} & \int_{-\infty}^{\infty}\frac{\mathrm{d}\nu}{2\pi}\,e^{ix\nu}\,M_g(\nu,\xi\nu,t,z^2) \,, \nonumber \\
H_q^{\text{pseudo}}(x,\xi,t,z^2) = {} & \int_{-\infty}^{\infty}\frac{\mathrm{d}\nu}{2\pi}\,e^{ix\nu}\,\mathcal{M}^q_{PP}(\nu,\xi\nu,t,z^2) \,.
\end{align}%
Applying the same transform to the coordinate-space kernels acting on the partonic tree phases yields the pseudo-\GPD{} kernels $C^{\text{pseudo}}_{ij,PP}(x,\xi)$.
The integral over $\alpha$ then becomes a convolution over the parent parton's momentum fraction $y$ at rescaled skewness $\xi/\abs{y}$; for the gluon pseudo-\GPD{},
\begin{align}
\label{eq:gpd-match-mom}
H_g^{\text{pseudo}}(x,\xi,t,z^2) = {} & H_g(x,\xi,t;\mu^2) + \frac{\alphas}{2\pi}\Big[ \int_{0}^{1}\frac{\mathrm{d}y}{y}\,C^{\text{pseudo}}_{gg,PP}\Big(\frac{x}{y},\frac{\xi}{y}\Big)\,H_g(y,\xi,t;\mu^2) \nonumber \\
& \quad + \sum_q\int_{-1}^{1}\mathrm{d}y\,\mathrm{sign}(y)\,C^{\text{pseudo}}_{gq,PP}\Big(\frac{x}{y},\frac{\xi}{|y|}\Big)\,H_q(y,\xi,t;\mu^2) \Big] \,,
\end{align}%
with the quark counterpart given in \cref{app:hadron}.
Both $H_g(y,\xi,t;\mu^2)$ and $C^{\text{pseudo}}_{gg,PP}(x,\xi)$ are even in their first arguments, so the gluon integral over $[-1,1]$ with the tree-normalization factor $1/2$ folds onto $y\in[0,1]$.
Throughout this work, the gluon kernels act on $H_g(y,\xi,t;\mu^2)$ (which reduces to $y\,g(y)$ at $\xi=t=0$): $C^{\text{pseudo}}_{gg,PP}(x,\xi)$ is analytic and nonvanishing at $x=0$, so matching $H_g^{\text{pseudo}}(x)/x$ onto $H_g(y)/y$ with measure $\mathrm{d}y/y$ would introduce a $1/x$ pole at $x=0$.

Transforming instead with respect to $\zt$ at fixed $\xi$ and fixed average longitudinal momentum $P^z$, written in terms of $\nu=\zt P^z$ via $z^2=-\nu^2/(P^z)^2$, defines the quasi-\GPD{}s,
\begin{align}
\label{eq:gpd-quasi-def}
H_g^{\text{quasi}}(x,\xi,t,P^z) = {} & \int_{-\infty}^{\infty}\frac{\mathrm{d}\nu}{2\pi}\,e^{ix\nu}\,M_g\big(\nu,\xi\nu,t,-\nu^2/(P^z)^2\big) \,, \nonumber \\
H_q^{\text{quasi}}(x,\xi,t,P^z) = {} & \int_{-\infty}^{\infty}\frac{\mathrm{d}\nu}{2\pi}\,e^{ix\nu}\,\mathcal{M}^q_{PP}\big(\nu,\xi\nu,t,-\nu^2/(P^z)^2\big) \,.
\end{align}%
Since $\zt^2=\nu^2/(P^z)^2$ varies inside the Fourier integral, $\LmuP$ is transformed together with the correlator~\cite{Monahan:2026skv}.
In the resulting quasi-\GPD{} kernels $C^{\text{quasi}}_{ij,PP}(x,\xi)$, the scale dependence enters through
\begin{align}
\label{eq:gpd-LmuQ}
\LmuQ = {} & \log(\mu^2 / (4 (P^z)^2)) \,, \quad P^z = \frac{p^z+p'^z}{2} \,,
\end{align}%
defined with the average hadron momentum $P^z$, reducing at $p'=p$ to the expression of ref.~\cite{Monahan:2026skv}.

\begin{figure}[t]
	\centering
	\includegraphics[width=0.65\linewidth]{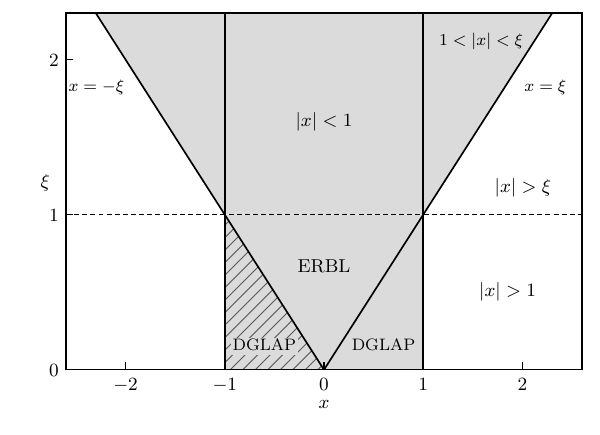}
	\caption{Support regions of the one-loop momentum-space matching kernels in the $(x,\xi)$ plane, bounded by $x=\pm 1$ and $x=\pm\xi$. Gray shading marks the pseudo-\GPD{} support ($\abs{x}\leq 1$ for $0<\xi<1$, widening to $\abs{x}\leq\xi$ for $\xi>1$); the unshaded exterior is populated only by the quasi-\GPD{} kernels. In the hatched triangle $-1<x<-\xi$ below $\xi=1$, the quark-in-quark pseudo-\GPD{} kernel vanishes while the other three channels remain nonzero.}
	\label{fig:gpd-regions}
\end{figure}

At nonzero skewness, the momentum-space kernels are piecewise distributions partitioned by $x=\pm\xi$ and $x=\pm 1$ (\cref{fig:gpd-regions}).
For $0<\xi<1$, the interval $\abs{x}\leq 1$ splits into the central \ERBL{} region $\abs{x}<\xi$ and the outer \DGLAP{} regions $\xi<\abs{x}<1$. The exterior $\abs{x}>1$ is populated only by the quasi-\GPD{} kernels.
We express endpoint and tail subtractions using the single-subtraction plus prescription $[g(x)]^{[a,b]}_{(+c)}$, acting on a test function $\phi(x)$ as~\cite{Monahan:2026skv}
\begin{equation}
\label{eq:gpd-plus-def}
\int_{-\infty}^{\infty}\mathrm{d}x\,[g(x)]^{[a,b]}_{(+c)}\phi(x) = \int_a^b\mathrm{d}x\,g(x)\big(\phi(x)-\phi(c)\big) \,.
\end{equation}
Across all four channels and both momentum representations, the one-loop kernels are continuous across $x=\pm\xi$ (requiring no plus-distribution subtractions at those points) and carry no $\delta(x\mp\xi)$ or $\delta(x)$ terms. The only $\delta$-function contributions are the forward ones, namely the endpoint contact terms at $x=\pm 1$ and, for quasi-\GPD{}s, boundary distributions at $x=\pm\infty$.

Outside the pseudo-\GPD{} support, the one-loop quasi-\GPD{} kernel is determined entirely by the transform of the $\LmuP$ coefficient of the pseudo-\GPD{} kernel, as in the forward case~\cite{Monahan:2026skv}.
Fourier-transforming $\LmuP$ over all $\zt$ integrates through the short-distance limit $\zt\to 0$, generating a $1/\abs{x}$ tail at large $\abs{x}$ whose integral is \UV{}-divergent.
In dimensional regularization, this divergence is regulated by a compensating $1/\epsilon$ pole localized in the boundary distributions $\delta^\pm(1/x)/x^2$ at $x=\pm\infty$, which act on a test function $\phi(x)$ as $\lim_{x\to\pm\infty}\phi(x)$ and vanish identically at every finite $x$~\cite{Monahan:2026skv}.
In all four channels, both the leading $1/\abs{x}$ tail coefficient and the weights of $\delta^\pm(1/x)/x^2$ are fixed by the zeroth Mellin moments in $x$ of the partonic kernels, which are $\xi$-independent constants by polynomiality.
Both quantities therefore coincide with their forward counterparts in our standard tail-subtraction representation, which keeps the tail-subtraction endpoints fixed at $x=0$ and $\pm 1$ rather than shifting them to $\pm\xi$ (see \cref{app:quasi}).

Although a hadronic state has physical skewness $\xi<1$, the convolution \eqref{eq:gpd-match-mom} evaluates the partonic kernel at $(x/y,\xi/\abs{y})$, so integrating over the hadronic \ERBL{} region $\abs{y}<\xi$ requires the kernels at partonic skewness $\xi/\abs{y}>1$.
For $\xi>1$, the pseudo-\GPD{} support widens to $[-\xi,\xi]$, where every kernel vanishes continuously at $x=\pm\xi$ with no $\delta$-function terms there, while the contact coefficients at $x=\pm 1$ and the Mellin moments remain identical to those for $0<\xi<1$.
We numerically verify all momentum-space kernels against the Fourier transform of their coordinate-space kernel. In addition, we verify that the coordinate-space $\nu^n$ coefficients and pseudo-\GPD{} $x^n$ moments in the quark-in-quark and gluon-in-gluon channels are even polynomials in $\xi$ of degree at most $n$.\par
\section{Matching kernels in the \MSBAR{} scheme}
\label{sec:results}

We present the one-loop \MSBAR{} coordinate-space matching kernels $\mathcal{C}_{ij,PP}(\alpha,\bar\nu)$ entering \cref{eq:gpd-match-coord} for each of the four flavor-singlet channels. In the limit $\xi\to 0$, our results exactly reproduce the results of ref.~\cite{Monahan:2026skv}. We provide the corresponding momentum-space kernels and auxiliary gluon structures in \cref{app:momentum,app:auxiliary,app:ancillary}.

\subsection{Quark in quark}
\label{sec:qq}

The off-forward kernel of the unpolarized quark operator, $\overline{\Psi}(z/2)\tau_f\gamma^0\,W(z/2,-z/2)\Psi(-z/2)$, is known and provides a direct cross-check of our framework.
The coordinate-space \MSBAR{} matching kernel in \cref{eq:gpd-match-coord} is
\begin{align}
\label{eq:gpd-qq-coord-PP}
\mathcal{C}_{qq,PP}(\alpha,\bar\nu) = {} & C_F\Big\{ 2\Big(1 + \LmuP\Big)\,\delta(\bar\alpha) - 2\,\Big[\frac{2\log\bar\alpha + \alpha}{\bar\alpha}\Big]^{[0,1]}_{(+1)}\,\cos(\bar\alpha\bar\nu) \nonumber \\
& \quad - 2\LmuP\,\Big[\frac{\alpha}{\bar\alpha}\Big]^{[0,1]}_{(+1)}\,\cos(\bar\alpha\bar\nu) + \Big(1 - \LmuP\Big)\,\bar\alpha\,j_0(\bar\alpha\bar\nu) \Big\} \,,
\end{align}%
where $\bar\alpha=1-\alpha$, and the spherical Bessel functions $j_0$ and $j_1$ entering the coordinate-space kernels throughout this section are
\begin{align}
\label{eq:gpd-coord-bessel}
\frac{\sin(\bar\alpha\bar\nu)}{\bar\nu} = {} & \bar\alpha\,j_0(\bar\alpha\bar\nu)\,, \qquad \frac{\bar\alpha^{2}}{\bar\nu}\,j_1(\bar\alpha\bar\nu) = \frac{\sin(\bar\alpha\bar\nu)}{\bar\nu^{3}} - \frac{\bar\alpha\cos(\bar\alpha\bar\nu)}{\bar\nu^{2}} \,.
\end{align}%
Here and in all coordinate-space kernels below, the plus prescription $[g(\alpha)]^{[0,1]}_{(+1)}$ acts on the entire product that it multiplies, subtracting at $\alpha=1$ the product of the modulation factor and the light-cone \GITD{} $\mathcal{H}_i(\alpha\nu,\alpha\bar\nu,t;\mu^2)$.
After converting to our operator orientation and sign of $\xi$ (see \cref{app:literature}), \cref{eq:gpd-qq-coord-PP} reproduces the \MSBAR{} coordinate-space kernel of Yao, Ji and Zhang~\cite{Yao:2022vtp} and---up to the local \UV{} factor left unspecified in ref.~\cite{Radyushkin:2019owq}, which cancels in the ratio scheme (\cref{sec:ratio})---the coordinate-space kernel of Radyushkin~\cite{Radyushkin:2019owq}.

For $0<\xi<1$, transforming \cref{eq:gpd-qq-coord-PP} to momentum space (see \cref{app:pseudo}) yields a pseudo-\GPD{} kernel $C^{\text{pseudo}}_{qq,PP}(x,\xi)$ supported on $[-\xi,1]$ (\cref{fig:gpd-regions}).
This kernel has a single endpoint contact term at $x=1$ and none at $x=-1$, with the plus distribution subtracted at $x=1$ acting across the internal boundary $x=\xi$ over $[-\xi,1]$.
In the quasi-\GPD{} kernel $C^{\text{quasi}}_{qq,PP}(x,\xi)$, the plus prescription at $x=1$ acts over the entire real line.
Away from $x=1$, these quasi-\GPD{} densities reproduce the converted quark quasi-\GPD{} kernel of Yao, Ji and Zhang~\cite{Yao:2022vtp}; our decomposition fixes the $\delta(1-x)$ contact term explicitly, whereas ref.~\cite{Yao:2022vtp} leaves the $x=1$ endpoint prescription implicit and omits the $x=\pm\infty$ boundary distributions.

\subsection{Gluon in gluon}
\label{sec:gg}

For the lattice gluon operator $O^{(3)}$, which isolates $\widetilde{\mathcal{M}}^g_{PP}$ in \cref{eq:gpd-gg-weights}, the gluon-in-gluon coordinate-space \MSBAR{} kernel $\mathcal{C}_{gg,O^{(3)}}(\alpha,\bar\nu)=\mathcal{C}_{gg,PP}(\alpha,\bar\nu)$ is
\begin{align}
\label{eq:gpd-gg-coord-PP}
\mathcal{C}_{gg,PP}(\alpha,\bar\nu) = {} & C_A\Big\{ 2\Big(-1 + \LmuP\Big)\,\delta(\bar\alpha) - 4\,\Big[\frac{1 + \log\bar\alpha}{\bar\alpha}\Big]^{[0,1]}_{(+1)}\,\cos(\bar\alpha\bar\nu) \nonumber \\
& \quad - 2\LmuP\,\Big[\frac{\alpha^{2}}{\bar\alpha}\Big]^{[0,1]}_{(+1)}\,\cos(\bar\alpha\bar\nu) + 4\,\cos(\bar\alpha\bar\nu) \nonumber \\
& \quad + 2\alpha\Big(1 - 2\LmuP\Big)\,\bar\alpha\,j_0(\bar\alpha\bar\nu) + 2\Big(2 - 3\LmuP\Big)\,\frac{\bar\alpha^{2}}{\bar\nu}\,j_1(\bar\alpha\bar\nu) \Big\} \,.
\end{align}

Combining \cref{eq:gpd-gg-coord-PP} and the five auxiliary tilde form-factor kernels in \cref{app:auxiliary} (\cref{eq:gpd-gg-coord-zz,eq:gpd-gg-coord-zP,eq:gpd-gg-coord-PPzz,eq:gpd-gg-coord-gg}) with the weights of \cref{eq:gpd-gg-weights} gives the matching kernels for $O_{g,u}$ and $O_{g,u}^{\text{full}}$~\cite{Yao:2022vtp}.
After the convention conversions of \cref{app:literature}, we reproduce both coordinate-space kernels of ref.~\cite{Yao:2022vtp} and their momentum-space quasi-\GPD{} densities away from $x=\pm 1$, where endpoint contact coefficients depend on the plus-prescription decomposition.
Through \cref{eq:gpd-O3-identity}, this agreement determines $\mathcal{C}_{gg,O^{(3)}}$ up to the single auxiliary kernel $\mathcal{C}_{gg,PPzz}$, which we verified by an independent second derivation of $\widetilde{\mathcal{M}}^g_{PPzz}$.
Although $O^{(3)}$, $O_{g,u}$ and $O_{g,u}^{\text{full}}$ match onto the same light-cone \GPD{}, $O^{(3)}$ and $O_{g,u}$ differ in their finite parts, $\nu=0$ integral (where our $O_{g,u}$ value matches ref.~\cite{Yao:2022vtp}, \cref{app:literature}), quasi-\GPD{} $1/\abs{x}$ tails, and $x=\pm\infty$ boundary distributions; a lattice extraction based on $O^{(3)}$ therefore cannot use the matching kernel of $O_{g,u}$.

In momentum space, $C^{\text{pseudo}}_{gg,PP}(x,\xi)$ and $C^{\text{quasi}}_{gg,PP}(x,\xi)$ are even in $x$, so their endpoint contact terms $\delta(1\mp x)$ have equal coefficients.
For $O^{(3)}$, these contact coefficients are independent of $\xi$ in both representations, whereas for the auxiliary structures $\widetilde{\mathcal{M}}^g_{zP}$ and $\widetilde{\mathcal{M}}^g_{Pz}$ the quasi-\GPD{} contact coefficients depend on $\xi$.
As the partonic skewness approaches unity ($\xi/y\to 1$ in the gluon-in-gluon term of \cref{eq:gpd-match-mom}), the intervals between $\pm\xi/y$ and $\pm 1$ shrink smoothly to the endpoints $x=\pm 1$, leaving finite and identical contact weights from below and above unity with no additional endpoint term in the hadronic convolution.

\begin{figure}[t]
	\centering
	\includegraphics[width=0.9\linewidth]{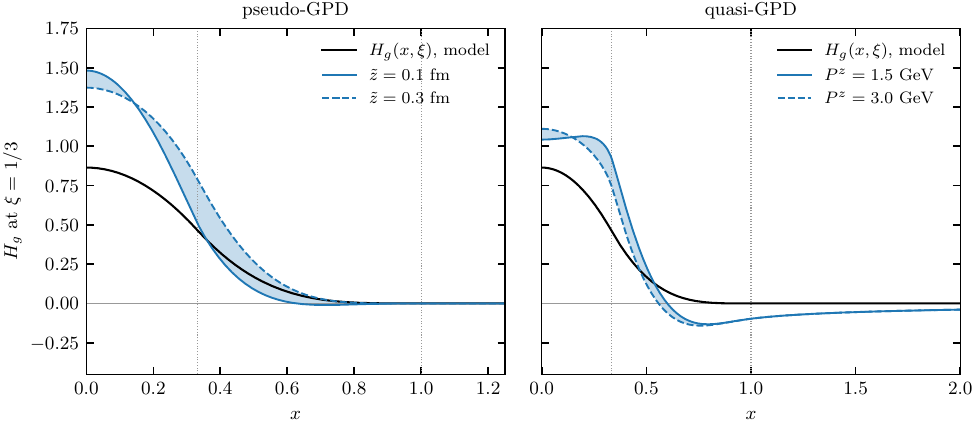}
	\caption{One-loop \MSBAR{} gluon-in-gluon matching for $O^{(3)}$ applied to the model light-cone gluon \GPD{} from the double distribution $F(\beta,\alpha)=\big((1-\abs{\beta})^2-\alpha^2\big)(1-\beta^2)$ at $\xi=1/3$ (with $\int_0^1\mathrm{d}x\,H_g(x,\xi)=14/45$), evaluated at $\alphas=0.30$ and $\mu=2$~GeV. Solid black: model $H_g(x,\xi)$; vertical dotted lines: $x=\xi$ and $x=1$. Left: \MSBAR{} pseudo-\GPD{} $H_g^{\text{pseudo}}(x,\xi,z^2)$ at $\zt=0.1$~fm (solid blue) and $\zt=0.3$~fm (dashed blue), with the shaded band between them. Right: \MSBAR{} quasi-\GPD{} $H_g^{\text{quasi}}(x,\xi,P^z)$ at $P^z=1.5$~GeV (solid blue) and $P^z=3$~GeV (dashed blue), with boundary distributions at $x=\pm\infty$ omitted. Only the gluon-in-gluon contribution is included.}
	\label{fig:gpd-impact}
\end{figure}

\Cref{fig:gpd-impact} compares a double-distribution~\cite{Radyushkin:1998es,Musatov:1999xp} model light-cone gluon \GPD{} $H_g(x,\xi)$ at $\xi=1/3$ with the one-loop \MSBAR{} pseudo-\GPD{} and quasi-\GPD{} obtained from the gluon-in-gluon term of $O^{(3)}$ alone.
In both panels, the one-loop contribution is comparable to the model \GPD{} itself.
At $x\approx 0.1$, the pseudo-\GPD{} exceeds the model $H_g$ by $60\%$ to $66\%$ between $\zt=0.3$~fm and $\zt=0.1$~fm, and the quasi-\GPD{} exceeds it by $28\%$ to $32\%$ between $P^z=1.5$~GeV and $P^z=3$~GeV.
Above $x=\xi$, the quasi-\GPD{} reshapes the curve, turning negative at larger $x$ before following the $1/\abs{x}$ tail into $x>1$.
At fixed $\mu=2$~GeV, the one-loop \MSBAR{} gluon-in-gluon correction for this model is therefore not a small perturbation, and the representation (pseudo vs.\ quasi) strongly affects the matched curve, with a milder dependence on the external scale ($\zt$ or $P^z$) over the plotted range.

\subsection{Gluon in quark}
\label{sec:gq}

For $O^{(3)}$, with the transverse index sum continued to $d-2$ directions (\cref{sec:renormalization}), the gluon-in-quark coordinate-space \MSBAR{} kernel entering \cref{eq:gpd-match-coord} is
\begin{align}
\label{eq:gpd-gq-coord-PP}
\mathcal{C}_{gq,PP}(\alpha,\bar\nu) = {} & C_F\Big\{ \Big(1 - \LmuP\Big)\,\delta(\bar\alpha) + 2\Big(1 - \LmuP\Big)\,\bar\alpha\,j_0(\bar\alpha\bar\nu) \Big\} \,.
\end{align}%
Here $\mathcal{C}_{gq,PP}$ acts on the $\nu$-even combination built from the antisymmetric part of the quark light-cone \GITD{},
\begin{equation}
\label{eq:gpd-gq-odd}
\frac{i}{\nu}\sum_q\big[\mathcal{H}_q(\alpha\nu,\alpha\bar\nu,t;\mu^2)-\mathcal{H}_q(-\alpha\nu,-\alpha\bar\nu,t;\mu^2)\big] \,.
\end{equation}
The coefficient of $\LmuP$ coincides for $O^{(3)}$, $O_{g,u}$ and $O_{g,u}^{\text{full}}$, whereas the finite part is operator dependent and differs from those of $O_{g,u}$ and $O_{g,u}^{\text{full}}$ in ref.~\cite{Yao:2022vtp}; we reproduce both gluon-in-quark kernels after convention conversion (see \cref{app:literature}) and include them in the ancillary file (\cref{app:ancillary}).

In momentum space, $C^{\text{pseudo}}_{gq,PP}(x,\xi)$ and $C^{\text{quasi}}_{gq,PP}(x,\xi)$ for $O^{(3)}$ have no $\delta(1\mp x)$ contact terms at $x=\pm 1$.
For $0<\xi<1$, the pseudo-\GPD{} kernel ends at $x=\pm 1$ in a $\xi$-independent step to zero, whereas the quasi-\GPD{} kernel continues into $\abs{x}>1$ with the $\xi$-independent $1/\abs{x}$ tail and $x=\pm\infty$ boundary distributions of \cref{sec:forms}.

\subsection{Quark in gluon}
\label{sec:qg}

In the quark-in-gluon channel, averaging over $d-2$ external gluon polarizations (\cref{sec:renormalization}) gives the coordinate-space \MSBAR{} matching kernel per quark flavor,
\begin{align}
\label{eq:gpd-qg-coord-PP}
\mathcal{C}_{qg,PP}(\alpha,\bar\nu) = {} & T_R\Big\{ -\alpha\LmuP\,\bar\alpha\,j_0(\bar\alpha\bar\nu) - 2\LmuP\,\frac{\bar\alpha^{2}}{\bar\nu}\,j_1(\bar\alpha\bar\nu) \Big\} \,,
\end{align}%
which reproduces the converted kernel of Yao, Ji and Zhang~\cite{Yao:2022vtp} (\cref{app:literature}).
In momentum space, $C^{\text{pseudo}}_{qg,PP}(x,\xi)$ and $C^{\text{quasi}}_{qg,PP}(x,\xi)$ have no contact terms at $x=\pm 1$.
For $0<\xi<1$, the pseudo-\GPD{} kernel ends at $x=\pm 1$ in steps of opposite sign; the quasi-\GPD{} kernel falls off as $1/(x\abs{x})$ at large $\abs{x}$, with neither a $1/\abs{x}$ tail nor boundary distributions at $x=\pm\infty$.\par
\section{Ratio and hybrid schemes}
\label{sec:schemes}

Both the ratio and hybrid renormalization schemes used on the lattice normalize the space-like correlator by its forward zero-momentum matrix element ($\nu=0$, $\xi=0$, $t=0$).
For the quark operator, this normalization works just as in the forward limit. For the gluon operator $O^{(3)}$, however, singlet mixing at vanishing Ioffe time generates an uncanceled remainder if the target's spin-2 quark-to-gluon moment ratio at $(\xi,t)$ is different from its forward value.

\subsection{Ratio scheme}
\label{sec:ratio}

Dividing the space-like correlator at squared separation $z^2$ by its zero-momentum matrix element~\cite{Orginos:2017kos,Radyushkin:2017lvu,Zhang:2018ggy,Balitsky:2019krf,Monahan:2026skv} removes multiplicative Wilson-line \UV{} divergences nonperturbatively.
Away from the forward limit, setting the external spatial three-momenta to zero in the hadron rest frame fixes $\Delta=0$ and $\xi=0$, so the denominator remains the forward zero-momentum element and defines the reduced pseudo-\GITD{}s
\begin{align}
\label{eq:gpd-ratio-def}
\frac{M_g(\nu,\bar\nu,t,z^2)}{M_g(0,0,0,z^2)\big|_{\xi=0}} \,, \qquad \frac{\mathcal{M}^q_{PP}(\nu,\bar\nu,t,z^2)}{\mathcal{M}^q_{PP}(0,0,0,z^2)\big|_{\xi=0}} \,.
\end{align}%
We indicate $\xi=0$ explicitly in the denominator: although $\bar\nu=\xi\nu$ vanishes at $\nu=0$ for any $\xi$, taking $\nu\to 0$ at fixed $\xi\neq 0$ retains $\xi^2$-dependent spin-2 moments in the gluon correlator, whereas the rest-frame zero-momentum denominator fixes $\xi=0$ as well as $t=0$.

For the quark operator, the Dirac form factor $\int_{-1}^1\mathrm{d}x\,H_q(x,\xi,t;\mu^2)=F_1^q(t)$ is $\xi$-independent (reducing to the vector charge $F_1^q(0)$ in the forward denominator), and dividing by $\mathcal{M}^q_{PP}(0,0,0,z^2)\big|_{\xi=0}$ subtracts the $\nu=0$ integral of the coordinate-space kernel.
Integrating \cref{eq:gpd-qq-coord-PP} at $\bar\nu=0$ gives the $\xi$-independent value
\begin{align}
\label{eq:gpd-qq-coord-PP-nu0}
\mathcal{C}_{qq,PP}(\nu=0) = {} & \int_0^1\mathrm{d}\alpha\,\mathcal{C}_{qq,PP}(\alpha,0) = C_F\Big(\frac{5}{2} + \frac{3}{2}\LmuP\Big) \,.
\end{align}%
The quark-in-gluon term in \cref{eq:gpd-match-coord} carries an explicit factor of $\nu$ and vanishes at $\nu=0$ for any gluon distribution, so the forward denominator removes the entire $\nu=0$ one-loop contribution of the quark operator at nonzero skewness as well.
The resulting ratio-scheme coordinate-space kernel is
\begin{align}
\label{eq:gpd-qq-ratio-coord-PP}
& \mathcal{C}_{qq,PP}(\alpha,\bar\nu) - \mathcal{C}_{qq,PP}(\nu=0)\,\delta(\bar\alpha) \nonumber \\
& \quad = C_F\Big\{ \Big(-\frac{1}{2} + \frac{1}{2}\LmuP\Big)\,\delta(\bar\alpha) - 2\,\Big[\frac{2\log\bar\alpha + \alpha}{\bar\alpha}\Big]^{[0,1]}_{(+1)}\,\cos(\bar\alpha\bar\nu) \nonumber \\
& \qquad - 2\LmuP\,\Big[\frac{\alpha}{\bar\alpha}\Big]^{[0,1]}_{(+1)}\,\cos(\bar\alpha\bar\nu) + \Big(1 - \LmuP\Big)\,\bar\alpha\,j_0(\bar\alpha\bar\nu) \Big\} \,.
\end{align}%
Inverting the one-loop matching relation of ref.~\cite{Dutrieux:2026grg} (at $\zt^2\mu^2=1$, \cref{app:literature}) to match the direction of \cref{eq:gpd-match-coord} reproduces \cref{eq:gpd-qq-ratio-coord-PP} identically, as do the converted ratio-scheme kernels of refs.~\cite{Radyushkin:2019owq,Yao:2022vtp}.

For the gluon operator $O^{(3)}$, both the $\nu=0$ integral of $\mathcal{C}_{gg,PP}$ (\cref{eq:gpd-gg-coord-PP}) and the $\nu=0$ moment of $\mathcal{C}_{gq,PP}$ (\cref{eq:gpd-gq-coord-PP}) acting on \cref{eq:gpd-gq-odd} are likewise independent of $\xi$:
\begingroup
\belowdisplayskip=3pt
\begin{align}
\label{eq:gpd-gg-coord-PP-nu0}
\mathcal{C}_{gg,PP}(\nu=0) = {} & \int_0^1\mathrm{d}\alpha\,\mathcal{C}_{gg,PP}(\alpha,0) = C_A\Big(\frac{8}{3} + \frac{5}{6}\LmuP\Big) \,.
\end{align}%
\abovedisplayskip=3pt
\begin{align}
\label{eq:gpd-gq-coord-PP-moment}
2\int_0^1\mathrm{d}\alpha\,\alpha\,\mathcal{C}_{gq,PP}(\alpha,0) = {} & \frac{8}{3}\,C_F\Big(1 - \LmuP\Big) \,.
\end{align}%
\endgroup
By analogy with the quark channel, one might expect $M_g(0,0,0,z^2)\big|_{\xi=0}$ to cancel the entire $\nu=0$ one-loop contribution at $\xi\neq 0$.
Singlet mixing, however, couples the gluon and quark operators at $\nu=0$, bringing in the spin-2 Mellin moments of the target's \GPD{}s---the $n=0$ moment of $H_g$ and the $n=1$ moment of $H_q$.
We parameterize these spin-2 moments in terms of the gravitational form factors $A^{g,q}_{2,0}(t)$ and $A^{g,q}_{2,2}(t)$ (related to refs.~\cite{Diehl:2003ny,Hackett:2023rif} by $A^{g,q}_{2,0}=A_{g,q}$ and $A^{g,q}_{2,2}=4C_{g,q}=D_{g,q}$), whose forward limits $A^{g,q}_{2,0}(0)=\langle x\rangle_{g,q}$ give the momentum fractions:
\begin{align}
\label{eq:gpd-gff-def}
\int_{-1}^{1}\mathrm{d}x\,H_g(x,\xi,t;\mu^2) = {} & 2\big[A^g_{2,0}(t) + \xi^2A^g_{2,2}(t)\big] \,, \qquad \langle x\rangle_g = A^g_{2,0}(0) \,, \nonumber \\
\int_{-1}^{1}\mathrm{d}x\,x\,H_q(x,\xi,t;\mu^2) = {} & A^q_{2,0}(t) + \xi^2A^q_{2,2}(t) \,, \qquad \langle x\rangle_q = A^q_{2,0}(0) \,.
\end{align}%
The hadronic gluon relations below are written for the $H_g$ amplitude; the spin-flip distributions $E_{g,q}$ enter with their own spin-2 form factors in the numerator over the same forward zero-momentum denominator.

Evaluating the ratio \eqref{eq:gpd-ratio-def} at $\nu\to 0$, we find that the reduced gluon pseudo-\GITD{} retains a one-loop remainder governed by the gravitational form-factor mismatch $\Delta_{\text{mix}}(\xi,t)$,
\begin{align}
\label{eq:gpd-gg-ratio-nu0}
\frac{M_g(\nu,\bar\nu,t,z^2)}{M_g(0,0,0,z^2)\big|_{\xi=0}}\bigg|_{\nu\to0} = {} & \frac{A^g_{2,0}(t) + \xi^2A^g_{2,2}(t)}{\langle x\rangle_g} + \frac{\alphas}{2\pi}\,C_F\,\frac{4}{3}\,(1 - \LmuP)\,\frac{\Delta_{\text{mix}}(\xi,t)}{\langle x\rangle_g} \,, \nonumber \\
\Delta_{\text{mix}}(\xi,t) \equiv {} & \sum_q\big(A^q_{2,0}(t) + \xi^2A^q_{2,2}(t)\big) - \frac{\sum_q\langle x\rangle_q}{\langle x\rangle_g}\big(A^g_{2,0}(t) + \xi^2A^g_{2,2}(t)\big) \,.
\end{align}%
Singlet mixing cancels at $\nu=0$ only when $\Delta_{\text{mix}}(\xi,t)=0$, that is, when the target's spin-2 quark-to-gluon moment ratio at $(\xi,t)$ coincides with the forward ratio $\sum_q\langle x\rangle_q/\langle x\rangle_g$ evaluated in the denominator.
At $t=0$, where the moments differ from their forward values only through $A^{g,q}_{2,2}(0)$, the remainder in \cref{eq:gpd-gg-ratio-nu0} is proportional to $\xi^2$ and vanishes for a target with no $\xi^2$ dependence in those moments.
At $t\neq 0$, which is unavoidable at $\xi\neq 0$ for a massive hadron and possible even at $\xi=0$, the $t$ dependence of $A^{g,q}_{2,0}(t)$ enters $\Delta_{\text{mix}}(\xi,t)$ as well.
The $\LmuP$ term in \cref{eq:gpd-gg-ratio-nu0} is the one-loop renormalization-group evolution of the numerator's spin-2 moments that the forward denominator cannot cancel.

We expand \cref{eq:gpd-ratio-def} to one loop, at arbitrary Ioffe time, to yield the coordinate-space matching rule for the reduced gluon pseudo-\GITD{}:
\begin{align}
\label{eq:gpd-gg-ratio-rule}
\frac{M_g(\nu,\bar\nu,t,z^2)}{M_g(0,0,0,z^2)\big|_{\xi=0}} = {} & \frac{\mathcal{H}_g(\nu,\bar\nu,t;\mu^2)}{2\langle x\rangle_g} + \frac{\alphas}{2\pi}\,\frac{1}{2\langle x\rangle_g}\Big\{ \nonumber \\
& \quad \int_0^1\mathrm{d}\alpha\,\Big[\mathcal{C}_{gg,PP}(\alpha,\bar\nu) - \mathcal{C}_{gg,PP}(\nu=0)\,\delta(\bar\alpha)\Big]\,\mathcal{H}_g(\alpha\nu,\alpha\bar\nu,t;\mu^2) \nonumber \\
& \quad + \int_0^1\mathrm{d}\alpha\,\mathcal{C}_{gq,PP}(\alpha,\bar\nu) \nonumber \\
& \qquad \frac{i}{\nu}\sum_q\Big[\mathcal{H}_q(\alpha\nu,\alpha\bar\nu,t;\mu^2) - \mathcal{H}_q(-\alpha\nu,-\alpha\bar\nu,t;\mu^2)\Big] \nonumber \\
& \quad - 2\int_0^1\mathrm{d}\alpha\,\alpha\,\mathcal{C}_{gq,PP}(\alpha,0)\,\frac{\sum_q\langle x\rangle_q}{2\langle x\rangle_g}\,\mathcal{H}_g(\nu,\bar\nu,t;\mu^2)\Big\} \,.
\end{align}%
Requiring the forward momentum-fraction ratio $\sum_q\langle x\rangle_q/\langle x\rangle_g$ as external input is already a feature of the forward hadronic gluon ratio at $\xi=0$, where the same third term enters \cref{eq:gpd-gg-ratio-rule}~\cite{Chen:2024jkb,Deng:2026pch}.
At $\xi=t=0$, this term equals the moment-dependent endpoint shift of ref.~\cite{Deng:2026pch} evaluated for $O^{(3)}$, $-\frac{\alphas C_F}{2\pi}\frac{4}{3}(1-\LmuP)\frac{\sum_q\langle x\rangle_q}{\langle x\rangle_g}\delta(\bar\alpha)$, whereas the constant $2$ in their printed shift belongs to the single component $g^{ij}\widetilde{O}_{g,tijt}$.
Nonzero skewness and momentum transfer introduce the mismatch at $\nu\to 0$ between the second and third terms that produces \cref{eq:gpd-gg-ratio-nu0} and leaves the reduced gluon pseudo-\GITD{} dependent on the short-distance squared separation $z^2$ at $\nu=0$.
By contrast, the gluon ratio-scheme kernel of ref.~\cite{Yao:2022vtp} normalizes by a zero-momentum matrix element in a gluon partonic state.
In our reading, that corresponds to omitting the quark term from the denominator, which leaves a $\log\zt^2$ dependence at $\nu=0$ for a hadronic target even at $\xi=t=0$.

\subsection{Hybrid scheme}
\label{sec:hybrid}

For quasi-distributions at large separation, the hybrid scheme~\cite{Ji:2020brr,Chou:2022drv,Yao:2022vtp,Good:2025daz,Holligan:2023jqh,Chen:2024jkb,Holligan:2025baj,Deng:2026pch} normalizes the correlator by the forward zero-momentum denominator evaluated at $z_\star=\min(\abs{\zt},z_s)$.
This matches the short-distance ratio normalization for $\abs{\zt}\leq z_s$ to a fixed normalization at the cutoff $z_s$ for $\abs{\zt}>z_s$, with vanishing linear mass counterterm $\delta m=0$ in dimensional regularization (cf.\ lattice self-renormalization~\cite{LatticePartonLPC:2021gpi}).
Across refs.~\cite{Ji:2020brr,Chou:2022drv,Yao:2022vtp,Good:2025daz,Holligan:2023jqh,Chen:2024jkb,Holligan:2025baj,Deng:2026pch}, this coordinate-space hybrid normalization agrees at one loop up to whether quark--gluon mixing is retained in the denominator; differences in momentum-space plus prescriptions and operator coefficients are detailed in \cref{app:literature}.

For the quark quasi-\GPD{}, the quark-in-quark hybrid kernel $C^{\text{hybrid}}_{qq,PP}(x,\xi)$ adds a single $\xi$-independent sine-integral subtraction to the pointwise density $C^{\text{quasi}}_{qq,PP}(x,\xi)\big|_{x\neq 1}$ (dropping the contact and boundary terms) under a plus prescription applied over the whole real line at $x=1$:
\begin{align}
\label{eq:gpd-qq-hybrid}
C^{\text{hybrid}}_{qq,PP}(x,\xi) = {} & \Big[ C^{\text{quasi}}_{qq,PP}(x,\xi)\big|_{x\neq1} + C_F\,\frac{3}{2}\,\frac{2\,\mathrm{Si}\big((x-1)\lambda_s\big)}{\pi\,(x-1)} \Big]^{(-\infty,\infty)}_{(+1)} \,, \nonumber \\
\lambda_s = {} & z_s P^z \,, \quad \lambda_s \to |y|\,\lambda_s \ \text{in eq.~\eqref{eq:gpd-match-quasi} (\cref{app:hadron})} \,.
\end{align}%
Here $\mathrm{Si}(v)=\int_0^v\mathrm{d}u\,\sin u/u$.
This single plus distribution over the whole real line has no $\delta(1-x)$ contact term and no boundary distributions at $x=\pm\infty$, and the short-distance subtraction cancels the $1/\abs{x}$ tails at large $\abs{x}$ as in the forward limit~\cite{Ji:2020brr,Chou:2022drv}.
In the quark-in-gluon channel, the hybrid kernel coincides with the \MSBAR{} kernel.
We provide the hadronic convolution with rescaled cutoff $\abs{y}\lambda_s$ in \cref{app:hadron}, and compare with published forward hybrid plus prescriptions in \cref{app:literature}.

For $O^{(3)}$, dividing by the forward zero-momentum denominator $M_g(0,0,0,-z_\star^2)\big|_{\xi=0}$ at $z_\star=\min(\abs{\zt},z_s)$ shifts the \MSBAR{} matching kernel by a $\xi$-independent coordinate subtraction.
In the gluon-in-gluon channel, Fourier-transforming this subtraction gives the partonic hybrid kernel for both $0<\xi<1$ and $\xi>1$ ($\lambda_s=z_s P^z$),
\begin{align}
\label{eq:gpd-gg-hybrid}
C^{\text{hybrid}}_{gg,PP}(x,\xi) = {} & \Big[ F^{\text{hybrid}}_{gg,PP}(x,\xi;\lambda_s) \Big]^{[0,\infty)}_{(+1)} + \Big[ F^{\text{hybrid}}_{gg,PP}(x,\xi;\lambda_s) \Big]^{(-\infty,0]}_{(+(-1))} \,, \nonumber \\
F^{\text{hybrid}}_{gg,PP}(x,\xi;\lambda_s) = {} & C^{\text{quasi}}_{gg,PP}(x,\xi)\big|_{x\neq\pm 1} + C_A\,\frac{5}{6}\left[\frac{2\,\mathrm{Si}\big((x-1)\lambda_s\big)}{\pi\,(x-1)} + \frac{2\,\mathrm{Si}\big((x+1)\lambda_s\big)}{\pi\,(x+1)}\right] \,.
\end{align}%
The coefficient $\frac{5}{6}C_A$ is the $C_A$ part of the $N_z=0$ forward hybrid coefficient $B_g^{\mathrm{unpolar}}$ of ref.~\cite{Deng:2026pch}.
The gluon-in-gluon density is singular at both $x=+1$ and $x=-1$, so \cref{eq:gpd-gg-hybrid} uses split half-line plus prescriptions over $[0,\infty)$ and $(-\infty,0]$.
As in the quark hybrid kernel \eqref{eq:gpd-qq-hybrid}, all endpoint contact terms at $x=\pm 1$, all $x=\pm\infty$ boundary distributions (including the \MSBAR{} $1/\epsilon$ boundary pole, \cref{sec:forms,app:quasi}), and the $-\frac{5}{3}C_A/\abs{x}$ tail cancel identically for all $\xi$, leaving an $\mathcal{O}(1/x^2)$ falloff at large $\abs{x}$.
As $z_s\to\infty$, \cref{eq:gpd-gg-hybrid} reduces to the momentum-space gluon-in-gluon ratio kernel; on even test functions, the split half-line plus prescriptions on the sine-integral bracket coincide with plus prescriptions over the whole real line at $x=\pm 1$.

Rescaling the hybrid gluon correlator by $2\langle x\rangle_g$ so that the tree-level quasi-\GPD{} equals $H_g(x,\xi,t;\mu^2)$, the full hadronic singlet matching rule reads
\begin{align}
\label{eq:gpd-gg-hybrid-rule}
& H_g^{\text{hybrid}}(x,\xi,t,P^z;z_s) = H_g(x,\xi,t;\mu^2) + \frac{\alphas}{2\pi}\Bigg\{ \nonumber \\
& \quad \int_0^1\frac{\mathrm{d}y}{y}\,C^{\text{hybrid}}_{gg,PP}\Big(\frac{x}{y},\frac{\xi}{y}\Big)\Big|_{\substack{\LmuQ\to\LmuQ-\log y^2 \\ \lambda_s\to y\lambda_s}}\,H_g(y,\xi,t;\mu^2) \nonumber \\[4pt]
& \quad + \sum_q\int_{-1}^{1}\mathrm{d}y\,\mathrm{sign}(y)\,C^{\text{quasi}}_{gq,PP}\Big(\frac{x}{y},\frac{\xi}{|y|}\Big)\Big|_{\LmuQ\to\LmuQ-\log y^2}\,H_q(y,\xi,t;\mu^2) \nonumber \\
& \quad - C_F\,\frac{4}{3}\,\frac{\sum_q\langle x\rangle_q}{\langle x\rangle_g}\Bigg[ \big(1 - \LmuQ - 2\gamma_{\text{E}} - \log\lambda_s^2\big)\,H_g(x,\xi,t;\mu^2) \nonumber \\
& \qquad + \int_0^1\mathrm{d}y\,\left(\frac{2\,\mathrm{Si}\big((x-y)\lambda_s\big)}{\pi\,(x-y)} + \frac{2\,\mathrm{Si}\big((x+y)\lambda_s\big)}{\pi\,(x+y)}\right) H_g(y,\xi,t;\mu^2) \nonumber \\
& \qquad + \left(-1 + \frac{1}{\epsilon} + \LmuQ\right)\big(A^g_{2,0}(t) + \xi^2 A^g_{2,2}(t)\big)\left(\frac{\delta^+(1/x)}{x^2} + \frac{\delta^-(1/x)}{x^2}\right) \Bigg] \Bigg\} \,.
\end{align}%
In the third term, generated by quark mixing in the forward zero-momentum denominator across both $\abs{\zt}\leq z_s$ and $\abs{\zt}>z_s$, the hadronic rescalings $\LmuQ\to\LmuQ-\log y^2$ and $\lambda_s\to y\lambda_s$ (\cref{app:hadron}) cancel between $\LmuQ$ and $\log\lambda_s^2$ in the local coefficient of $H_g$, align the sine-integral kernel to $(x\mp y)\lambda_s$, and leave the $x=\pm\infty$ boundary weight outside the $y$ integral.

The point $\nu\to 0$ lies inside the short-distance ratio region $\abs{\zt}\leq z_s$, so the singlet-mixing mismatch $\Delta_{\text{mix}}(\xi,t)$ of \cref{eq:gpd-gg-ratio-nu0} governs the large-$\abs{x}$ behavior of \cref{eq:gpd-gg-hybrid-rule}.
At one loop, the hybrid gluon quasi-\GPD{} retains a residual $1/\abs{x}$ tail and a boundary term $B_g^{\text{hybrid}}(\xi,t)\big[\delta^+(1/x)/x^2+\delta^-(1/x)/x^2\big]$, with equal weight at each of $x=+\infty$ and $x=-\infty$:
\begin{align}
\label{eq:gpd-gg-hybrid-tail}
H_g^{\text{hybrid}}(x,\xi,t,P^z;z_s) \to {} & \frac{\alphas}{2\pi}\,C_F\,\frac{8}{3}\,\frac{\Delta_{\text{mix}}(\xi,t)}{|x|} \quad (|x|\to\infty) \,, \nonumber \\
B_g^{\text{hybrid}}(\xi,t) = {} & \frac{\alphas}{2\pi}\,C_F\left(-\frac{4}{3} + \frac{4}{3\epsilon} + \frac{4}{3}\LmuQ\right)\Delta_{\text{mix}}(\xi,t) \,.
\end{align}%
As discussed in \cref{sec:forms}, the boundary distributions $\delta^\pm(1/x)/x^2$, together with the $1/\epsilon$ pole in $B_g^{\text{hybrid}}$, vanish identically at every finite $x$.
Pointwise hybrid matching at finite $x$ is therefore completely \UV{} and \IR{} finite---retaining a finite residual $1/\abs{x}$ tail---and $B_g^{\text{hybrid}}$ contributes only to infinite-range $x$-moment integrals when $\Delta_{\text{mix}}(\xi,t)\neq 0$.
In the forward limit $\xi=t=0$, where $\Delta_{\text{mix}}(0,0)=0$, both the residual tail and the boundary distribution (including its $1/\epsilon$ pole) cancel identically and the gluon momentum fraction is preserved at one loop, matching refs.~\cite{Chen:2024jkb,Deng:2026pch}.
At generic $\xi\neq 0$ or $t\neq 0$, these uncanceled $\Delta_{\text{mix}}(\xi,t)$ terms are the momentum-space counterpart of the short-distance logarithm in \cref{eq:gpd-gg-ratio-nu0}.
We include both the rescaled and unrescaled gluon hybrid rules in the ancillary file (detailed in \cref{app:ancillary}), and compare with published gluon hybrid kernels~\cite{Yao:2022vtp,Chen:2024jkb,Good:2025daz,Deng:2026pch} in \cref{app:literature}.\par
\section{Conclusions}
\label{sec:conclusions}

We have derived the one-loop \MSBAR{}, ratio-scheme and hybrid-scheme matching kernels for $O^{(3)}=\mathcal{G}^{0ii0}+\mathcal{G}^{jiij}$ ($i,j\in\{1,2\}$ transverse, where $\mathcal{G}^{\mu\nu\rho\sigma}$ denotes the gauge-linked $G^{\mu\nu}W G^{\rho\sigma}$ correlator) and for the unpolarized quark operator at $\xi\neq 0$ across all four flavor-singlet channels. Our results enable lattice \QCD{} extractions of unpolarized gluon \GPD{}s from $O^{(3)}$ in coordinate space or in momentum space (including the $\xi>1$ regime required in hadronic convolutions).
In the \MSBAR{} scheme, skewness modifies the momentum-space kernels pointwise without introducing $\delta$-function terms at $x=\pm\xi$ or altering the forward $1/\abs{x}$ tails, $O^{(3)}$ endpoint contact terms at $x=\pm 1$, or $x=\pm\infty$ boundary distributions.

The departure from the forward limit enters in the ratio and hybrid schemes for $O^{(3)}$, which we discuss in \cref{sec:schemes}.
When $\Delta_{\text{mix}}(\xi,t)\neq 0$, singlet mixing in the numerator leaves an uncanceled remainder when normalized by the forward zero-momentum denominator: a short-distance $\log\zt^2$ term at $\nu\to 0$ in the reduced gluon pseudo-\GITD{} (see \cref{eq:gpd-gg-ratio-nu0}), and a residual $1/\abs{x}$ tail plus $x=\pm\infty$ boundary weight in the hybrid gluon quasi-\GPD{} (\cref{eq:gpd-gg-hybrid-tail}). The corresponding $1/\epsilon$ pole vanishes at every finite $x$ and enters only infinite-range $x$-moment integrals.
Lattice analyses in the ratio or hybrid scheme should therefore match through \cref{eq:gpd-gg-ratio-rule} or \cref{eq:gpd-gg-hybrid-rule}, which require the same forward momentum-fraction ratio already needed at $\xi=0$, or match an \MSBAR{}-renormalized correlator directly using \cref{sec:results,app:momentum,app:ancillary}.
For the quark operator, no singlet mixing enters at $\nu=0$, so the forward denominator removes a $\xi$-independent contribution in both schemes just as at $\xi=0$.

Connecting lattice correlators to the physical observables that motivate gluon \GPD{} studies requires two ingredients beyond the leading-power matching kernels derived here.
First, power corrections proportional to $t z^2$ and $m^2 z^2$---both kinematic target-mass and momentum-transfer corrections and genuine higher-twist contributions---are not treated here. For quark quasi- and pseudo-\GPD{}s, Braun and Jiang recently showed that kinematic power corrections can be sizable at realistic lattice kinematics~\cite{Braun:2026rgj} (see also ref.~\cite{Braun:2023alc}, and ref.~\cite{Braun:2024snf} for genuine higher-twist renormalon effects).
Second, determining the total gluon angular momentum via Ji's sum rule~\cite{Ji:1996ek} requires both the $t\to 0$ extrapolation of the moments and the distribution $E_g$ alongside $H_g$ (defined in \cref{sec:conventions}).
We present the kernels and scheme rules that provide the perturbative matching needed to extract the $x$ dependence of $H_g$ from lattice matrix elements of $O^{(3)}$ at the skewness of the simulation.

\section*{Note added}

While we were finalizing this manuscript, ref.~\cite{Ji:2026cpj} presented one-loop \MSBAR{} matching kernels for off-forward quark and gluon quasi- and pseudo-\GPD{}s with arbitrary Lorentz indices in coordinate and momentum space.
Our work provides an independent cross-check of their unpolarized \MSBAR{} kernels across the four flavor-singlet channels---covering $O^{(3)}$, all six collinear gluon form factors (mapped from their open-index gluon correlator $\mathbf{G}^{\mu\nu\alpha\beta}$ via the one-loop identity $\mathbf{G}^{0303}=\frac{1}{2}\mathbf{G}^{ijij}$), $O_{g,u}$ and $O_{g,u}^{\text{full}}$---in coordinate space and pseudo-\GPD{} momentum space for both $0<\xi<1$ and $\xi>1$ (see the comparison in \cref{app:literature}).
In quasi-\GPD{} momentum space, our results agree pointwise in every interior and exterior region and on compactly supported test functions, while our representation explicitly retains the $x=\pm\infty$ boundary distributions $\delta^\pm(1/x)/x^2$ omitted in ref.~\cite{Ji:2026cpj}.
Beyond this cross-check, our paper supplies the off-forward ratio- and hybrid-scheme matching rules for $O^{(3)}$ needed in lattice analyses, including the singlet-mixing $\Delta_{\text{mix}}(\xi,t)$ short-distance logarithm, residual $1/\abs{x}$ tail and boundary weight (\cref{sec:schemes}).
We also provide the $x=\pm\infty$ boundary-distribution analysis (\cref{sec:forms,app:quasi}), single-integral $(\nu,\bar\nu)$ coordinate-space kernels for pseudo-\GITD{} fits, the explicit one-loop verification that no $1/t$ enhancement enters $O^{(3)}$ (\cref{sec:conventions}), and a machine-readable Mathematica ancillary file containing all kernels and scheme rules (\cref{app:ancillary}).

Separately, ref.~\cite{Deng:2026pch} presented a forward ($\xi=t=0$) open-index analysis of gluon \PDF{}s in the ratio and hybrid schemes with renormalization-group resummation.
For $O^{(3)}$ (their $g^{ij}(\widetilde{O}_{g,tijt}+\widetilde{O}_{g,\perp ij\perp})$) and $O_{g,u}$ (their $g^{ij}\widetilde{O}_{g,zijz}$), our $\xi\to 0$ ratio- and hybrid-scheme kernels agree with theirs in coordinate and momentum space (\cref{app:literature}); like ref.~\cite{Ji:2026cpj}, their momentum-space kernels omit $x=\pm\infty$ boundary distributions, so in the gluon-in-quark channel the agreement is pointwise.\par

\appendix

\crefalias{section}{appendix}
\crefalias{subsection}{appendix}
\crefalias{subsubsection}{appendix}

\section{Momentum-space kernels}
\label{app:momentum}

For $0<\xi<1$, \cref{app:pseudo} collects the momentum-space pseudo-\GPD{} matching kernels of $O^{(3)}$ and of the quark operator across all four flavor-singlet channels.
For the quasi-\GPD{} kernels, \cref{app:quasi} displays the $\xi$-independent components---endpoint contact coefficients at $x=\pm 1$, boundary distributions at $x=\pm\infty$, and asymptotic $1/\abs{x}$ tail coefficients---together with the relation fixing the exterior kernel at $\abs{x}>1$ from the pseudo-\GPD{} scale-logarithm coefficient.
The complete region-by-region quasi-\GPD{} kernels and all momentum-space kernels for $\xi>1$ are provided in the ancillary file (\cref{app:ancillary}).
Each kernel is decomposed over the regions of \cref{fig:gpd-regions} using the plus prescription $[g(x)]^{[a,b]}_{(+c)}$ and boundary distributions $\delta^\pm(1/x)/x^2$ defined in \cref{sec:forms}; the subtraction point $c$ need not lie inside $[a,b]$, as in the central \ERBL{} brackets $[\cdots]^{[-\xi,\xi]}_{(+1)}$ and $[\cdots]^{[-\xi,\xi]}_{(+(-1))}$ below, where a single endpoint subtraction is split across regions.

\subsection{Pseudo-distribution kernels}
\label{app:pseudo}

For $0<\xi<1$, the gluon-in-gluon pseudo-\GPD{} kernel of $O^{(3)}$ is even in $x$ and supported on $[-1,1]$:
\begin{align}
\label{eq:gpd-gg-pseudo-PP}
C^{\text{pseudo}}_{gg,PP}(x,\xi) = {} & C_A\Big\{ \Big( -2 + 2\,\LmuP \Big)\delta(1-x) \nonumber \\
& \quad + \Big( -2 + 2\,\LmuP \Big)\delta(1+x) \nonumber \\
& \quad + \Big[ -\frac{4}{1 + x} + \frac{2}{1 + x}\,\log(1 + \xi) + \frac{2}{1 + x}\,\log(1 - \xi) - \frac{4}{1 + x}\,\log(1 + x) \nonumber \\
& \qquad - \frac{2\,(x^{2} + \xi^{2} + 4x\xi^{2} + x^{2}\xi^{2} + \xi^{4})}{(1 + x)\,(1 - \xi)^{2}\,(1 + \xi)^{2}}\,\LmuP \Big]^{[-1,-\xi]}_{(+(-1))} \nonumber \\
& \quad + \Big( \frac{2\,(8 + 3x + 3x^{2} - 9\xi^{2} + 2x^{3} - 3x\xi^{2})}{3\,(1 - \xi)^{2}\,(1 + \xi)^{2}} \nonumber \\
& \qquad - \frac{2\,(1 + x)\,(1 + x^{2} - 2\xi^{2})}{(1 - \xi)^{2}\,(1 + \xi)^{2}}\,\LmuP \Big)\theta(-1<x<-\xi) \nonumber \\
& \quad + \Big[ -\frac{2}{1 + x} + \frac{2}{1 + x}\,\log(1 + \xi) - \frac{2}{1 + x}\,\log(1 + x) \nonumber \\
& \qquad - \frac{(x - \xi)^{2}}{(1 + x)\,(1 + \xi)^{2}}\,\LmuP \Big]^{[-\xi,\xi]}_{(+(-1))} \nonumber \\
& \quad + \Big[ -\frac{2}{1 - x} + \frac{2}{1 - x}\,\log(1 + \xi) - \frac{2}{1 - x}\,\log(1 - x) \nonumber \\
& \qquad - \frac{(x + \xi)^{2}}{(1 - x)\,(1 + \xi)^{2}}\,\LmuP \Big]^{[-\xi,\xi]}_{(+1)} \nonumber \\
& \quad + \Big( -\frac{3x^{2} - 16\xi - 17\xi^{2}}{3\xi\,(1 + \xi)^{2}} \nonumber \\
& \qquad + \frac{x^{2} - 2\xi - 3\xi^{2}}{\xi\,(1 + \xi)^{2}}\,\LmuP \Big)\theta(-\xi<x<\xi) \nonumber \\
& \quad + \Big[ -\frac{4}{1 - x} + \frac{2}{1 - x}\,\log(1 + \xi) + \frac{2}{1 - x}\,\log(1 - \xi) - \frac{4}{1 - x}\,\log(1 - x) \nonumber \\
& \qquad - \frac{2\,(x^{2} + \xi^{2} - 4x\xi^{2} + x^{2}\xi^{2} + \xi^{4})}{(1 - x)\,(1 - \xi)^{2}\,(1 + \xi)^{2}}\,\LmuP \Big]^{[\xi,1]}_{(+1)} \nonumber \\
& \quad + \Big( \frac{2\,(8 - 3x + 3x^{2} - 9\xi^{2} - 2x^{3} + 3x\xi^{2})}{3\,(1 - \xi)^{2}\,(1 + \xi)^{2}} \nonumber \\
& \qquad - \frac{2\,(1 - x)\,(1 + x^{2} - 2\xi^{2})}{(1 - \xi)^{2}\,(1 + \xi)^{2}}\,\LmuP \Big)\theta(\xi<x<1) \Big\} \,.
\end{align}%
For the quark operator, the quark-in-quark kernel is supported on $[-\xi,1]$ and vanishes on $-1<x<-\xi$ (its $\delta(1-x)$ coefficient differs at $\xi\to 0$ from the printed forward form of ref.~\cite{Monahan:2026skv} only by a rearrangement of the plus prescription, with the complete distribution identical):
\begin{align}
\label{eq:gpd-qq-pseudo-PP}
C^{\text{pseudo}}_{qq,PP}(x,\xi) = {} & C_F\Big\{ \Big( 2 + 2\,\LmuP \Big)\delta(1-x) \nonumber \\
& \quad + \Big[ -\frac{x + \xi}{(1 - x)\,(1 + \xi)} + \frac{2}{1 - x}\,\log(1 + \xi) - \frac{2}{1 - x}\,\log(1 - x) \nonumber \\
& \qquad - \frac{x + \xi}{(1 - x)\,(1 + \xi)}\,\LmuP \Big]^{[-\xi,\xi]}_{(+1)} \nonumber \\
& \quad + \Big( \frac{x + \xi}{2\xi\,(1 + \xi)} - \frac{x + \xi}{2\xi\,(1 + \xi)}\,\LmuP \Big)\theta(-\xi<x<\xi) \nonumber \\
& \quad + \Big[ -\frac{2\,(x - \xi^{2})}{(1 - x)\,(1 - \xi)\,(1 + \xi)} + \frac{2}{1 - x}\,\log(1 + \xi) \nonumber \\
& \qquad + \frac{2}{1 - x}\,\log(1 - \xi) - \frac{4}{1 - x}\,\log(1 - x) \nonumber \\
& \qquad - \frac{2\,(x - \xi^{2})}{(1 - x)\,(1 - \xi)\,(1 + \xi)}\,\LmuP \Big]^{[\xi,1]}_{(+1)} \nonumber \\
& \quad + \Big( \frac{1 - x}{(1 - \xi)\,(1 + \xi)} - \frac{1 - x}{(1 - \xi)\,(1 + \xi)}\,\LmuP \Big)\theta(\xi<x<1) \Big\} \,.
\end{align}%
In the gluon-in-quark channel, the kernel is supported on $[-1,1]$ with no contact terms or plus distributions:
\begin{align}
\label{eq:gpd-gq-pseudo-PP}
C^{\text{pseudo}}_{gq,PP}(x,\xi) = {} & C_F\Big\{ \Big( \frac{2 + 2x + x^{2} - \xi^{2}}{(1 - \xi)\,(1 + \xi)} \nonumber \\
& \qquad - \frac{2 + 2x + x^{2} - \xi^{2}}{(1 - \xi)\,(1 + \xi)}\,\LmuP \Big)\theta(-1<x<-\xi) \nonumber \\
& \quad + \Big( -\frac{x^{2} - 2\xi - \xi^{2}}{\xi\,(1 + \xi)} \nonumber \\
& \qquad + \frac{x^{2} - 2\xi - \xi^{2}}{\xi\,(1 + \xi)}\,\LmuP \Big)\theta(-\xi<x<\xi) \nonumber \\
& \quad + \Big( \frac{2 - 2x + x^{2} - \xi^{2}}{(1 - \xi)\,(1 + \xi)} \nonumber \\
& \qquad - \frac{2 - 2x + x^{2} - \xi^{2}}{(1 - \xi)\,(1 + \xi)}\,\LmuP \Big)\theta(\xi<x<1) \Big\} \,.
\end{align}%
In the quark-in-gluon channel, the kernel per quark flavor is supported on $[-1,1]$ with no contact terms or plus distributions:
\begin{align}
\label{eq:gpd-qg-pseudo-PP}
C^{\text{pseudo}}_{qg,PP}(x,\xi) = {} & T_R\Big\{ \Big( \frac{1 + 2x + 2x^{2} - \xi^{2}}{(1 - \xi)^{2}\,(1 + \xi)^{2}}\,\LmuP \Big)\theta(-1<x<-\xi) \nonumber \\
& \quad - \Big( \frac{x}{\xi\,(1 + \xi)^{2}}\,\LmuP \Big)\theta(-\xi<x<\xi) \nonumber \\
& \quad - \Big( \frac{1 - 2x + 2x^{2} - \xi^{2}}{(1 - \xi)^{2}\,(1 + \xi)^{2}}\,\LmuP \Big)\theta(\xi<x<1) \Big\} \,.
\end{align}%
For $\xi>1$, the support widens to $[-\xi,\xi]$ as described in \cref{sec:forms}, and the explicit piecewise kernels are provided in the ancillary file (\cref{app:ancillary}).

\subsection{Quasi-distribution kernels}
\label{app:quasi}

Relative to the pseudo-\GPD{} kernels, the \MSBAR{} quasi-\GPD{} kernels $C^{\text{quasi}}_{ij,PP}(x,\xi)$ differ inside the support and additionally carry an asymptotic $1/\abs{x}$ tail for $\abs{x}>\max(1,\xi)$, boundary distributions $\delta^\pm(1/x)/x^2$ at $x=\pm\infty$, and modified endpoint contact coefficients at $x=\pm 1$.
Here $\LmuQ$ is defined by the average momentum $P^z$ (\cref{eq:gpd-LmuQ}), and the $1/\epsilon$ \UV{} pole in $\delta^\pm(1/x)/x^2$ arises from the $\zt\to 0$ Fourier integral of $\LmuP$ (\cref{sec:forms}).
Across all four channels, these three pieces are independent of $\xi$ and hold unchanged for both $0<\xi<1$ and $\xi>1$, where the $\delta^\pm(1/x)/x^2$ column gives the equal weight of each of $\delta^+(1/x)/x^2$ and $\delta^-(1/x)/x^2$:
\begin{equation}
\label{eq:gpd-quasi-fixed}
\begin{gathered}
\begin{array}{l|cccc}
 & \delta(1-x) & \delta(1+x) & \delta^\pm(1/x)/x^2 & \gamma_{ij} \\
\hline
C^{\text{quasi}}_{gg,PP}(x,\xi) & C_A\Big( \frac{8}{3} + \frac{5}{6}\,\LmuQ \Big) & C_A\Big( \frac{8}{3} + \frac{5}{6}\,\LmuQ \Big) & -C_A\Big( \frac{8}{3} + \frac{5}{6\epsilon} + \frac{5}{6}\,\LmuQ \Big) & \frac{5}{3}\,C_A \\
C^{\text{quasi}}_{qq,PP}(x,\xi) & C_F\Big( \frac{5}{2} + \frac{3}{2}\,\LmuQ \Big) & 0 & -C_F\Big( \frac{5}{4} + \frac{3}{4\epsilon} + \frac{3}{4}\,\LmuQ \Big) & \frac{3}{2}\,C_F \\
C^{\text{quasi}}_{gq,PP}(x,\xi) & 0 & 0 & C_F\Big( -\frac{4}{3} + \frac{4}{3\epsilon} + \frac{4}{3}\,\LmuQ \Big) & -\frac{8}{3}\,C_F \\
C^{\text{quasi}}_{qg,PP}(x,\xi) & 0 & 0 & 0 & 0 \\
\end{array} \\[1ex]
C^{\text{quasi}}_{ij,PP}(x,\xi) \to -\frac{\gamma_{ij}}{|x|} \,, \qquad C^{\text{quasi}}_{qg,PP}(x,\xi) \to \frac{2}{3}\,\frac{T_R}{x\,|x|} \qquad (|x|\to\infty) \,, \\
C^{\text{quasi}}_{ij,PP}(x,\xi) = -\int_{-1}^{1}\mathrm{d}u\,\frac{1}{|x-u|}\,\frac{\partial C^{\text{pseudo}}_{ij,PP}(u,\xi)}{\partial\LmuP} \quad (0<\xi<1,\ |x|>1) \,, \\
\gamma_{ij} = \int_{-1}^{1}\mathrm{d}u\,\frac{\partial C^{\text{pseudo}}_{ij,PP}(u,\xi)}{\partial\LmuP} \,.
\end{gathered}
\end{equation}%
The quark-in-gluon kernel has no $1/\abs{x}$ tail or boundary distribution, falling off as $1/(x\abs{x})$ at large $\abs{x}$.
Both the exterior integral (valid pointwise for $\abs{x}>1$) and the moment integral for $\gamma_{ij}$ in \cref{eq:gpd-quasi-fixed} are written for $0<\xi<1$, with the distributions of $\partial C^{\text{pseudo}}_{ij,PP}/\partial\LmuP$ acting on $1/\abs{x-u}$ and $1$; for $\xi>1$, the integration range widens to $[-\xi,\xi]$ with $\gamma_{ij}$ unchanged.
In the ancillary file's representation, endpoint plus subtractions are taken at $x=\pm 1$ on $[0,\infty)$ and $(-\infty,0]$ for $gg$, and at $x=1$ on $(-\infty,\infty)$ for $qq$.
The asymptotic tail subtraction is taken as $-\gamma_{ij}[1/x]^{[1,\infty)}_{(+\infty)}+\gamma_{ij}[1/x]^{(-\infty,-1]}_{(+(-\infty))}$ for $gg$ and $gq$, and as $-\gamma_{qq}[1/x]^{[1,\infty)}_{(+\infty)}-\gamma_{qq}[1/(1-x)]^{(-\infty,0]}_{(+(-\infty))}$ for $qq$, with the subtraction endpoints held fixed rather than shifted to $\pm\xi$; in this representation every entry in \cref{eq:gpd-quasi-fixed} is independent of $\xi$.

\subsection{Convolution with a hadron}
\label{app:hadron}

Convolving the partonic kernels with $H_g$ and $H_q$ evaluates each kernel at $(x/y,\xi/\abs{y})$, with measures reflecting the $x$-weighting and evenness of $H_g$.
The gluon pseudo-\GPD{} convolution is \cref{eq:gpd-match-mom}; the quark pseudo-\GPD{} convolution reads
\begin{align}
\label{eq:gpd-match-mom-quark}
H_q^{\text{pseudo}}(x,\xi,t,z^2) = {} & H_q(x,\xi,t;\mu^2) + \frac{\alphas}{2\pi}\Big[ \int_{-1}^{1}\frac{\mathrm{d}y}{|y|}\,C^{\text{pseudo}}_{qq,PP}\Big(\frac{x}{y},\frac{\xi}{|y|}\Big)\,H_q(y,\xi,t;\mu^2) \nonumber \\
& \quad + \int_{0}^{1}\frac{\mathrm{d}y}{y^2}\,C^{\text{pseudo}}_{qg,PP}\Big(\frac{x}{y},\frac{\xi}{|y|}\Big)\,H_g(y,\xi,t;\mu^2) \Big] \,.
\end{align}%
For quasi-\GPD{}s, a parent parton of fraction $y$ carries longitudinal momentum $yP^z$, shifting the partonic scale logarithm by $\LmuQ\to\LmuQ-\log y^2$ relative to the hadronic $\LmuQ$:
\begin{align}
\label{eq:gpd-match-quasi}
H_g^{\text{quasi}}(x,\xi,t,P^z) = {} & H_g(x,\xi,t;\mu^2) + \frac{\alphas}{2\pi}\Big[ \int_{0}^{1}\frac{\mathrm{d}y}{y}\,C^{\text{quasi}}_{gg,PP}\Big(\frac{x}{y},\frac{\xi}{y}\Big)\Big|_{\LmuQ\to\LmuQ-\log y^2}\,H_g(y,\xi,t;\mu^2) \nonumber \\
& \quad + \sum_q\int_{-1}^{1}\mathrm{d}y\,\mathrm{sign}(y)\,C^{\text{quasi}}_{gq,PP}\Big(\frac{x}{y},\frac{\xi}{|y|}\Big)\Big|_{\LmuQ\to\LmuQ-\log y^2}\,H_q(y,\xi,t;\mu^2) \Big] \,, \nonumber \\
H_q^{\text{quasi}}(x,\xi,t,P^z) = {} & H_q(x,\xi,t;\mu^2) + \frac{\alphas}{2\pi}\Big[ \int_{-1}^{1}\frac{\mathrm{d}y}{|y|}\,C^{\text{quasi}}_{qq,PP}\Big(\frac{x}{y},\frac{\xi}{|y|}\Big)\Big|_{\LmuQ\to\LmuQ-\log y^2}\,H_q(y,\xi,t;\mu^2) \nonumber \\
& \quad + \int_{0}^{1}\frac{\mathrm{d}y}{y^2}\,C^{\text{quasi}}_{qg,PP}\Big(\frac{x}{y},\frac{\xi}{|y|}\Big)\Big|_{\LmuQ\to\LmuQ-\log y^2}\,H_g(y,\xi,t;\mu^2) \Big] \,.
\end{align}%
Under this convolution, the boundary terms $\delta^\pm(1/x)/x^2$ of $C^{\text{quasi}}_{ij,PP}$ contribute at each of $x=\pm\infty$ the factor $\alphas/(2\pi)$ times the partonic weight of \cref{eq:gpd-quasi-fixed} evaluated at the hadronic $\LmuQ$ times $\int\mathrm{d}y\,w_{ij}(y)H_j(y,\xi,t;\mu^2)$, with $w_{gg}=1$ on $(0,1]$ and $w_{qq}=1$, $w_{gq}=y$ on $[-1,1]$ (summed over flavors $q$ for $ij=gq$).
Under $x\to x/y$, the $-\log y^2$ shift inside the partonic boundary weight cancels identically against the $\log y^2$ from rescaling the $1/\abs{x}$ tail subtraction, leaving the hadronic $\LmuQ$ outside the $y$ integral.
In the quark hybrid scheme (\cref{sec:hybrid}), $C^{\text{hybrid}}_{qq,PP}$ of \cref{eq:gpd-qq-hybrid} replaces $C^{\text{quasi}}_{qq,PP}$ in \cref{eq:gpd-match-quasi} with $\LmuQ\to\LmuQ-\log y^2$ and $\lambda_s\to\abs{y}\lambda_s$.\par
\section{Auxiliary gluon-in-gluon coordinate kernels}
\label{app:auxiliary}

Together with \cref{eq:gpd-gg-coord-PP} and the weights of \cref{eq:gpd-gg-weights}, the gluon-in-gluon coordinate-space \MSBAR{} matching kernel of any spatial gluon operator with $c_{PP}\neq 0$ in collinear kinematics follows from the five auxiliary tilde form-factor kernels:
\begin{align}
\label{eq:gpd-gg-coord-zz}
\mathcal{C}_{gg,zz}(\alpha,\bar\nu) = {} & C_A\Big\{ 4\,\frac{\bar\alpha^{2}}{\bar\nu}\,j_1(\bar\alpha\bar\nu) \Big\} \,.
\end{align}%
\begin{align}
\label{eq:gpd-gg-coord-zP}
\mathcal{C}_{gg,zP}(\alpha,\bar\nu) = {} & C_A\Big\{ \Big(\frac{1}{2} + \frac{1}{2}\LmuP\Big)\,\delta(\bar\alpha) + \Big[\frac{1}{\bar\alpha}\Big]^{[0,1]}_{(+1)}\,e^{-i\bar\alpha\bar\nu} \nonumber \\
& \quad - \bar\alpha\,e^{-i\bar\alpha\bar\nu} + 4\alpha\,\bar\alpha\,j_0(\bar\alpha\bar\nu) + 6\,\frac{\bar\alpha^{2}}{\bar\nu}\,j_1(\bar\alpha\bar\nu) \Big\} \,.
\end{align}%
\begin{align}
\label{eq:gpd-gg-coord-PPzz}
\mathcal{C}_{gg,PPzz}(\alpha,\bar\nu) = {} & C_A\Big\{ \Big(-1 - \LmuP\Big)\,\delta(\bar\alpha) - 2\,\Big[\frac{1}{\bar\alpha}\Big]^{[0,1]}_{(+1)}\,\cos(\bar\alpha\bar\nu) \nonumber \\
& \quad + 2\bar\alpha\,\cos(\bar\alpha\bar\nu) \Big\} \,.
\end{align}%
\begin{align}
\label{eq:gpd-gg-coord-gg}
\mathcal{C}_{gg,gg}(\alpha,\bar\nu) = {} & C_A\Big\{ 4\alpha\,\bar\alpha\,j_0(\bar\alpha\bar\nu) + 8\,\frac{\bar\alpha^{2}}{\bar\nu}\,j_1(\bar\alpha\bar\nu) \Big\} \,.
\end{align}%
The remaining structure satisfies $\mathcal{C}_{gg,Pz}(\alpha,\bar\nu)=\mathcal{C}_{gg,zP}(\alpha,-\bar\nu)$, so only $\mathcal{C}_{gg,zP}$ is displayed.\par
\section{Other conventions and published kernels}
\label{app:literature}

This appendix collects the convention, operator, and prescription maps connecting our results to the published literature.
Except for the forward $O^{(3)}$ short-distance shift of refs.~\cite{Balitsky:2019krf,Balitsky:2021qsr} (inherited by refs.~\cite{Good:2025daz,NieMiera:2025mwj,ChenChen:2025amm}) and the quark-hybrid plus-prescription and signed-cutoff issues in ref.~\cite{Ji:2020brr}, the differences detailed below reflect different operator projections, normalizations, or omitted $x=\pm\infty$ boundary distributions rather than discrepancies.

\subsection{Kinematic and operator conventions}
\label{app:lit-conventions}

\Cref{tab:gpd-conventions} maps the kinematic and operator conventions of the off-forward studies compared in \cref{sec:results,sec:schemes} onto \cref{sec:conventions}, where $P=(p+p')/2$, $\Delta=p'-p$ and $\xi=-\Delta^+/(2P^+)$ follow ref.~\cite{Ji:1998pc}, fields are placed symmetrically at $\pm z/2$ with $\nu=-P\cdot z$ and $\bar\nu=\xi\nu$, and $H_g(x,0,0)=x\,g(x)$~\cite{Diehl:2003ny}.
The skewness of Yao, Ji and Zhang~\cite{Yao:2022vtp} has the opposite sign, $\xi_{\text{YJZ}}=-\xi$.
The symmetric quark operators of refs.~\cite{Radyushkin:2019owq,Dutrieux:2026grg} and the gluon operator of ref.~\cite{Schoenleber:2024auy} relate to ours by $z\to -z$.
Under $z\to -z$, the invariants $(\nu,\bar\nu)$ of ref.~\cite{Dutrieux:2026grg} coincide with ours (whereas $\omega$ of ref.~\cite{Schoenleber:2024auy} maps to $-\nu$), and the matching bracket $[L+\ln(e^{2\gamma_\text{E}+1}/4)B]\otimes\mathcal{F}$ of ref.~\cite{Dutrieux:2026grg} at $\zt^2\mu^2=1$ gives minus \cref{eq:gpd-qq-ratio-coord-PP} evaluated at $\zt^2\mu^2=1$.
\begin{table}[htbp]
	\centering
	\small
	\caption{Transcribed kinematic and operator conventions in the off-forward literature compared with \cref{sec:conventions}. All gluon references listed use the same forward normalization: $H^g(x,0,0)=x\,g(x)$~\cite{Diehl:2003ny}, $H_g(x,0,0)=x\,g(x)$~\cite{Yao:2022vtp} (following ref.~\cite{Belitsky:2005qn}), and $\mathcal{F}_G^V(x,0,0)=x\,g(x)$~\cite{Ji:2026cpj}. A dash marks an entry that the reference does not state.}
	\label{tab:gpd-conventions}
	\begin{tabular}{@{}l >{\raggedright\arraybackslash}p{0.30\textwidth} >{\raggedright\arraybackslash}p{0.31\textwidth} >{\raggedright\arraybackslash}p{0.25\textwidth}@{}}
		\hline
		Ref. & Momentum transfer and skewness & Operator & Ioffe-time variables \\
		\hline
		\cite{Radyushkin:2019owq} & $P=(p_1+p_2)/2$, $\xi=(P_1-P_2)/(P_1+P_2)$ & $\bar{\psi}(0)\gamma^0 W(0,z_3)\psi(z_3)$ (symmetric $(-z_3/2,z_3/2)$ via $e^{-i\xi\nu}$) & $\nu=-P\cdot z=Pz_3$ \\
		\cite{Dutrieux:2026grg} & $P\equiv(p_i+p_f)/2$, $q\equiv p_f-p_i$, $t\equiv q^2$, $\xi\equiv -q^+/(2P^+)$ & $\bar{\psi}^q(-\tfrac{z}{2})\gamma^\mu\hat{W}(-\tfrac{z}{2},\tfrac{z}{2})\psi^q(\tfrac{z}{2})$ & $\nu=P\cdot z$, $\bar\nu=-(q\cdot z)/2$ \\
		\cite{Schoenleber:2024auy} & $P=(p+p')/2$, $\Delta=p'-p$, $t=\Delta^2$, $\xi=-\Delta^+/(2P^+)$ & $G^{\mu\nu}(-\tfrac{z}{2})W(-\tfrac{z}{2},\tfrac{z}{2})G^{\alpha\beta}(\tfrac{z}{2})$ between $\langle p',s'|$ and $|p,s\rangle$ & $\omega=-z\cdot P$, $\eta=-z\cdot\Delta/(2z\cdot P)$ \\
		\cite{Yao:2022vtp} & $\Delta^\mu=P_1^\mu-P_2^\mu$, $\xi=(P_1^+-P_2^+)/(P_1^++P_2^+)$ & $O_{q,g}(z_1,z_2)$ between $\langle P_1S_1|$ and $|P_2S_2\rangle$, $z_{12}^\mu=z_1^\mu-z_2^\mu$ & --- \\
		\cite{Diehl:2003ny} & $\Delta=p'-p$, $\xi=-(\Delta n_-)/(2P n_-)$ & $G^{+\mu}(-\tfrac{z}{2})G_\mu{}^{+}(\tfrac{z}{2})$ at $z^+=0$, $\mathbf{z}_\perp=0$ & --- \\
		\cite{Ji:2026cpj} & $P=(p+p')/2$, $\Delta=p'-p$, $t=\Delta^2$, $\xi=-n\cdot\Delta/(2n\cdot P)$ & $\mathbf{G}^{\mu\nu\alpha\beta}(-\tfrac{u}{2}v,\tfrac{u}{2}v)$, $v^\mu=(0,0,0,-1)$ & $\omega=u\,v\cdot P$, $\eta=-v\cdot\Delta/(2v\cdot P)$ \\
		\hline
	\end{tabular}
\end{table}

\subsection{Off-forward \MSBAR{} gluon kernels}
\label{app:lit-msbar}

\paragraph{Yao, Ji and Zhang~\cite{Yao:2022vtp}.}
Ref.~\cite{Yao:2022vtp} computes the off-forward one-loop matching at $t=0$ in Feynman gauge for $O_{g,u}=g^{\mu\nu}_\perp\mathbf{F}_{\mu\nu}$ and $O_{g,u}^{\text{full}}=g^{\mu\nu}\mathbf{F}_{\mu\nu}$ (\cref{sec:operator}), where ``the indices $\mu,\nu$ of the $O_{g,u}$ operator can be taken over all Lorentz components~($d$-dimension)''~\cite{Yao:2022vtp}.
Their tilde weights at $d=4$ are given in \cref{eq:gpd-gg-weights}, and their coordinate-space gluon-in-quark kernels are included in the ancillary file (\cref{app:ancillary}).
Their prefactor $2a_s C_A$ maps to $\alphas C_A/(2\pi)$, and their scale logarithm ${\rm L_z}=\ln\big[4e^{-2\gamma_\text{E}}/(-\mu^2z_{12}^2)\big]$ equals $-\LmuP$.
At $\nu=0$, our gluon-in-gluon integral for $O_{g,u}$ gives $4+\frac{11}{6}\LmuP$ in units of $\alphas C_A/(2\pi)$, reproducing their printed $Z_g^{(1)}/(2a_s C_A)$; the different $O^{(3)}$ value $\frac{8}{3}+\frac{5}{6}\LmuP$ (\cref{eq:gpd-gg-coord-PP-nu0}) reflects the different operator projection.

\paragraph{Ji, Schoenleber, Sufian and Syritsyn~\cite{Ji:2026cpj}.}
In the concurrent open-index calculation of ref.~\cite{Ji:2026cpj}, the separation vector $u\,v^\mu$ with $v^\mu=(0,0,0,-1)$ equals $-z^\mu=(0,0,0,-\zt)$ at $u=\zt$.
Their symmetric operator $\mathbf{G}^{\mu\nu\alpha\beta}(-\frac{u}{2}v,\frac{u}{2}v)$ therefore places the fields at $(+z/2,-z/2)$ in agreement with \cref{eq:gpd-matelem}, $(\omega,\eta)$ maps identically to $(\nu,\xi)$ at collinear $t=0$, and their scale logarithms satisfy $L=-\LmuP$ and $\tilde L=-\LmuQ-\log 4$.
In the unpolarized sector, their five independent projections---the four leading-twist combinations $g_{\perp ij}\mathbf{G}^{aibj}$ ($a,b\in\{0,3\}$, $g_{\perp ij}=-\delta_{ij}$) and the purely auxiliary projection $\mathbf{G}^{0303}$---map one-to-one onto the five-dimensional subspace of our six collinear gluon-in-gluon one-loop kernels constrained by $\mathcal{C}_{gg,zz}+\mathcal{C}_{gg,zP}+\mathcal{C}_{gg,Pz}+\mathcal{C}_{gg,PPzz}=2\mathcal{C}_{gg,gg}$ (which is equivalent at one loop to $\mathbf{G}^{0303}=\frac{1}{2}\mathbf{G}^{ijij}$).
In their notation, $O^{(3)}=g_{\perp ij}\mathbf{G}^{0i0j}-\mathbf{G}^{ijij}$ (reducing at one loop to $g_{\perp ij}\mathbf{G}^{0i0j}-2\mathbf{G}^{0303}$) and $O_{g,u}=-\zt^2\,g_{\perp ij}\mathbf{G}^{3i3j}$.
Under this map and their flavor-singlet quark convention $\mathcal{F}_Q^V(y,\xi)=\frac{1}{2}\sum_q[H_q(y,\xi)-H_q(-y,\xi)]$, our \MSBAR{} kernels agree identically with ref.~\cite{Ji:2026cpj} across all four channels, all six collinear gluon structures, $O_{g,u}$ and $O_{g,u}^{\text{full}}$ in coordinate, pseudo-\GPD{} and quasi-\GPD{} space for both $0<\xi<1$ and $\xi>1$, up to the boundary distributions $\delta^\pm(1/x)/x^2$ at $x=\pm\infty$ omitted in ref.~\cite{Ji:2026cpj}.

\subsection{Quark hybrid kernels}
\label{app:lit-quark-hybrid}

For the quark quasi-\GPD{} in our conventions (\cref{sec:conventions,sec:forms,sec:hybrid}), the forward limit $\xi\to 0$ of our ratio-scheme kernel reproduces Izubuchi et al.~\cite{Izubuchi:2018srq}, and the hybrid-minus-ratio bracket coincides with refs.~\cite{Ji:2020brr,Chou:2022drv,Yao:2022vtp}.
Our plus prescription over the whole real line at $x=1$ in \cref{eq:gpd-qq-hybrid} matches Chou and Chen~\cite{Chou:2022drv}.
By contrast, the plus prescription of Ji et al.~\cite{Ji:2020brr}---applying a $\beta$-regulated subtraction (equivalent to restricting to $\abs{x-1}\leq 1$, i.e.\ $[0,2]$) to $-1/\abs{1-x}$ alone while leaving the sine-integral term unsubtracted---differs by $3(\gamma_\text{E}+\log\lambda_s)\,\delta(1-x)$ in units of $\alphas C_F/(2\pi)$, integrating to $3(\gamma_\text{E}+\log\lambda_s)$ rather than zero.
In the hadronic convolution \eqref{eq:gpd-match-quasi}, where a parent parton of momentum fraction $y$ enters at $\abs{y}\lambda_s$ (\cref{eq:gpd-qq-hybrid}), evaluating the cutoff at $y\lambda_s$ without the modulus---as in a literal reading of ref.~\cite{Ji:2020brr}---reverses the sign of the sine-integral subtraction for $y<0$.

\subsection{Gluon ratio and hybrid kernels}
\label{app:lit-gluon-hybrid}

For $O^{(3)}$ in the ratio and hybrid schemes (\cref{eq:gpd-gg-ratio-rule,eq:gpd-gg-hybrid,eq:gpd-gg-hybrid-rule}), we map four published gluon hybrid calculations onto our conventions and operator basis.

\paragraph{Good, Yao and Lin~\cite{Good:2025daz} and refs.~\cite{Balitsky:2019krf,Balitsky:2021qsr,NieMiera:2025mwj,ChenChen:2025amm}.}
Ref.~\cite{Good:2025daz} (and subsequent continuum-limit analyses~\cite{NieMiera:2025mwj,ChenChen:2025amm}) treats $O^{(3)}$ in the forward limit without quark mixing using the coordinate-space kernels of Balitsky, Morris and Radyushkin~\cite{Balitsky:2019krf,Balitsky:2021qsr} (with the unreduced short-distance Wilson coefficient taken from ref.~\cite{Balitsky:2021qsr}).
Their hybrid-minus-ratio bracket coefficient $\frac{5}{6}C_A$ agrees identically with \cref{eq:gpd-gg-hybrid}, whereas in units of $\alphas C_A/(2\pi)$ their short-distance Wilson coefficient $\frac{3}{2}+\frac{5}{6}\LmuP$ differs from our $\frac{8}{3}+\frac{5}{6}\LmuP$ (\cref{eq:gpd-gg-coord-PP-nu0}) by $\text{ours}-\text{ref.~\cite{Good:2025daz}}=+\frac{7}{6}=\int_0^1\mathrm{d}x\,2(1-x)(1+x^2)$.
This shift reflects the exact $+(\alphas C_A/(2\pi))\,2(1-x)(1+x^2)$ excess of our forward $O^{(3)}$ pseudo-\PDF{} kernel (\cref{eq:gpd-gg-pseudo-PP} at $\xi\to 0$) over refs.~\cite{Balitsky:2019krf,Balitsky:2021qsr} on $0<x<1$~\cite{Monahan:2026skv}.

\paragraph{Chen and Chen~\cite{Chen:2024jkb}.}
Ref.~\cite{Chen:2024jkb} derives the forward ($\xi=t=0$) singlet hybrid matching for the longitudinally projected gluon operator $F^{z\alpha}W F_\alpha{}^z$.
Accounting for their normalization $\langle x\rangle_g^{\text{CC}}=2\langle x\rangle_g$ and integration range $y\in[-1,1]$, their $C_A$ bracket matches the forward limit of $O_{g,u}^{\text{full}}$ ($\frac{11}{6}C_A$, rather than $O^{(3)}$'s $\frac{5}{6}C_A$).
Their $C_F$ denominator cross-term logarithmic and sine-integral bracket matches our operator-independent forward limit identically, with $\Delta_{\text{mix}}(0,0)=0$ canceling the $C_F$ tail and boundary distributions and preserving the gluon momentum fraction at one loop.

\paragraph{Yao, Ji and Zhang~\cite{Yao:2022vtp}.}
For $O_{g,u}$ of ref.~\cite{Yao:2022vtp}, inserting the zero-momentum value $4+\frac{11}{6}\LmuP$ (\cref{app:lit-msbar}) into their general momentum-space hybrid formula gives a gluon-in-gluon hybrid-minus-ratio bracket coefficient of $\frac{11}{6}C_A$.
This exceeds $O^{(3)}$'s $\frac{5}{6}C_A$ by $+C_A$ due to the auxiliary structures present in $O_{g,u}$.

\paragraph{Deng et al.~\cite{Deng:2026pch}.}
Ref.~\cite{Deng:2026pch} computes forward ($\xi=t=0$) ratio- and hybrid-scheme matching for open-index gluon operators (their variable $\xi$ denotes the parton-momentum ratio $x/y$, not skewness, and their $L_z$ coincides with $\LmuP$).
Their projection $\widetilde{O}_g^{\mathrm{unpolar}_c}=g^{ij}(\widetilde{O}_{g,tijt}+\widetilde{O}_{g,\perp ij\perp})$ corresponds to $O^{(3)}$ and $g^{ij}\widetilde{O}_{g,zijz}$ to $O_{g,u}$; their singlet normalization has $\int_{-1}^1\mathrm{d}y\,y\Sigma(y)=2a_2^\Sigma$, with $a_2^g=\langle x\rangle_g$ and $a_2^\Sigma=\sum_q\langle x\rangle_q$ matching our forward moments.
In coordinate space at $\bar\nu=0$, their $\mathcal{C}_{g/g}^{(1),\mathrm{unpolar}_c}(u,L_z)$ equals the ratio-subtracted $\mathcal{C}_{gg,PP}(u,0)$, and integrating our $\mathcal{C}_{gq,PP}(\alpha,0)$ by parts against \cref{eq:gpd-gq-odd} gives $\mathcal{C}_{g/q}^{(1),\mathrm{unpolar}_c}(u,L_z)=\int_u^1\mathrm{d}\alpha\,\mathcal{C}_{gq,PP}(\alpha,0)$ (in units of $\alphas/(2\pi)$).

In momentum space at $\xi\to 0$, their ratio-scheme gluon-in-gluon kernels reproduce ours for both $O^{(3)}$ and $O_{g,u}$ (with $C_{g/g}^{\mathrm{ratio}}=c(x)+c(-x)$ after folding $y\in[-1,1]$ onto $[0,1]$), and their quark-row kernels match our $\xi\to 0$ limits; in the gluon-in-quark channel their kernel omits the $x=\pm\infty$ boundary distributions $\delta^\pm(1/x)/x^2$ and agrees with ours pointwise (up to a factor of $2$ between our $C_{gq,PP}$ and their $C_{g/q}$ reflecting their gluon tree normalization $\frac{1}{2}[\delta(1-x)+\delta(1+x)]$).
Their hybrid coefficient $B_g^{\mathrm{unpolar}}=C_A(\frac{5}{6}+\frac{N_z}{2})-\frac{4}{3}C_F\,a_2^\Sigma/a_2^g$ reproduces $\frac{5}{6}C_A$ for $O^{(3)}$ ($N_z=0$), $\frac{11}{6}C_A$ for $O_{g,u}$ ($N_z=2$), and the forward limit of our quark-mixing term in \cref{eq:gpd-gg-hybrid-rule}.
In units of $\alphas C_F/(2\pi)$, the constant $2$ in their displayed ratio-scheme shift $-(2-\frac{4}{3}L_z)a_2^\Sigma/a_2^g$ evaluates their main-text single-component projection $g^{ij}\widetilde{O}_{g,tijt}$ rather than $O^{(3)}$, for which the projection-dependent factor is $\frac{4}{3}(1-\LmuP)$.\par
\section{The ancillary file}
\label{app:ancillary}

The Mathematica ancillary file \texttt{gpd\_unpolarized\_oneloop.m} contains a single association covering all coordinate- and momentum-space results of this paper, together with a self-contained header documenting every symbol and field and a short usage example.
Entries are indexed by keys of the form \texttt{<channel>/<form>/<structure or operator>}---with \texttt{PP} denoting the leading-twist structure ($O^{(3)}$ for gluon operators and $\mathcal{M}^q_{PP}$ for the quark operator), and \texttt{/xiLt1} or \texttt{/xiGt1} distinguishing $0<\xi<1$ and $\xi>1$ for momentum-space kernels---alongside the special keys \texttt{coord/bessel}, \texttt{gg/coord/weights}, \texttt{gg/ratio/rule}, \texttt{qq/hybrid/PP} (valid for both $\xi$ regimes), and \texttt{gg/hybrid/rule}.
Each entry is an association giving its type, equation label (when printed in the paper), conventions, color factor (\texttt{"colour"}), and Mathematica expression \texttt{"expr"}; every one-loop \texttt{"expr"} already includes its color factor (\texttt{CA}, \texttt{CF}, or \texttt{TR}) and enters multiplied by $\alphas/(2\pi)$ alone.

Coordinate-space kernels are written in \texttt{alpha}, \texttt{nubar}, and \texttt{LmuP} using \texttt{SphericalBesselJ} for numerical stability near $\bar\nu=0$, with $\delta(1-\alpha)$ represented by \texttt{DeltaAbar[]} and $[g(\alpha)]^{[0,1]}_{(+1)}$ by \texttt{PlusAt1[g]} (subtracting at $\alpha=1$ the product of any multiplying modulation factor and the light-cone \GITD{}).
Momentum-space kernels are written in \texttt{x}, \texttt{xi}, \texttt{LmuP} or \texttt{LmuQ}, and the boundary-pole parameter \texttt{eps}, with $\delta(1-sx)$ and $\delta^s(1/x)/x^2$ ($s=\pm 1$) represented by \texttt{Delta1[s]} and \texttt{DeltaInf[s]}, $[g(x)]^{[a,b]}_{(+c)}$ by \texttt{PlusSub[g,\{a,b\},c]}, and $g(x)\,\theta(a<x<b)$ by \texttt{ThetaRegion[g,\{a,b\}]}.
In quasi-\GPD{} entries, the asymptotic tail intervals overlap the region-by-region intervals, so all terms in \texttt{"expr"} must be summed together.

Beyond the expressions printed in \cref{sec:results,sec:schemes,app:momentum,app:auxiliary}, the file supplies the complete piecewise quasi-\GPD{} kernels for $0<\xi<1$, all pseudo- and quasi-\GPD{} kernels for $\xi>1$, the coordinate-space kernel $\mathcal{C}_{gg,Pz}$, and all momentum-space kernels for the five auxiliary gluon structures $k\in\{zz,zP,Pz,PPzz,gg\}$.
It also supplies the coordinate- and momentum-space gluon-in-gluon kernels and $\nu=0$ values for $O_{g,u}$ (\texttt{Ogu}) and $O_{g,u}^{\text{full}}$ (\texttt{allL}), together with their coordinate-space gluon-in-quark kernels.
The three \texttt{relation} entries \texttt{gg/ratio/rule}, \texttt{qq/hybrid/PP}, and \texttt{gg/hybrid/rule} store the gluon ratio rule (\cref{eq:gpd-gg-ratio-rule}), the quark hybrid kernel (\cref{eq:gpd-qq-hybrid}), and the gluon hybrid singlet system (\cref{eq:gpd-gg-hybrid,eq:gpd-gg-hybrid-rule,eq:gpd-gg-hybrid-tail}), including \texttt{DeltaMix}, both \texttt{rescaled} and \texttt{unrescaled} forms, and the $\nu\to 0$ limit split into $\mathcal{O}(1)$ and $\mathcal{O}(\alphas)$ pieces.
Every kernel display in \cref{sec:results,sec:schemes,app:momentum,app:auxiliary} is generated from the same underlying expressions as this file.\par

	\newpage
	
\providecommand{\href}[2]{#2}\begingroup\raggedright\endgroup

\end{document}